# How material oscillators work: A tutorial on the hidden inductor

**Juan Bisquert**

Instituto de Tecnología Química (ITQ), Consejo Superior de Investigaciones Científicas-Universitat Politècnica de València, 46022, Valencia, Spain.

Email: jbisquer@itq.upv.es

## ABSTRACT

The basic electrical oscillator with a negative resistance is formed by three components, a capacitor, a negative resistance and an inductor. The first two are well known in materials and devices, but the inductor is normally understood as a coil. Many oscillators made of ionic, electrochemical and semiconductor materials do not contain any coil, and the inductive response is supplied by the internal dynamics of the material. The inductor is hidden. In this tutorial we explain what it is and how to find it. An inductor in series with a resistance is a current that increases with the voltage after a delay, and a conductance that needs a time to change can have this property. This element is called a chemical inductor. It provides the restoring force of the oscillation, and it produces a negative dynamic capacitance that can be measured. The strength of the inductor is the ratio of this capacitance to the capacitance of the circuit, and it determines the frequency at which the oscillation starts. We obtain the conditions of stability from the poles of the impedance and the Nyquist plot, and we explain how the instability of the stationary point leads to a stable cycle. We show how to recognize which components are provided by a material and which ones must be added, and we explain the relation to the edge of chaos of locally active memristors. When the conductance is activated by the current, a single slow variable provides the inductor and the negative resistance, and the device oscillates when a capacitor is added. The impedance of a thyristor illustrates the method, including the range of currents in which it oscillates. We show that the same description applies to oxides, molecular crystals, ionic memristors and electrochemical reactions, in which the slow variable is a temperature, an electronic state, a filament or a surface coverage.

# I. INTRODUCTION

Oscillations are used by nature to process information. The neurons of the brain form networks that oscillate at different frequencies, and these rhythms participate in the perception and in the memory [1]. This observation has inspired a type of physical computing in which the information is carried by the frequency and the phase of a set of oscillators, instead of the bits of a digital circuit [2,3]. The oscillators interact and synchronize, and in this way the network recognizes patterns and solves problems of optimization [2]. For example, four coupled nano-oscillators have been trained to recognize spoken vowels [4]. A single oscillator is also useful, since it produces the spikes of an artificial neuron [5], and close to the threshold of oscillation it amplifies a weak signal [6].

These applications need many oscillators that are small and consume little energy. The coil of the traditional circuits is difficult to integrate, and it is very convenient that the material itself provides the oscillation. Many memristors, semiconductor devices and organic transistors oscillate without any coil [5]. In order to design these devices we must understand how a material oscillates, and this is the subject of this tutorial.

The self-sustained oscillators of electronics have been described since the beginning of the twentieth century by three components. In the singing arc and in the triode circuit there is a capacitor, an inductor and an element that behaves as a negative resistance [7]. The negative resistance supplies the energy that is lost in each cycle. This element has been investigated in great detail in tunnel, Gunn and avalanche diodes. Kurokawa established that in the steady oscillation the negative resistance compensates the losses, and the total reactance of the circuit is zero [8]. The capacitor is present in any device that has two electrodes, and in many cases a larger capacitor is added to the device. The inductor is usually a coil that is added to the circuit.

In engineering it is well known that the coil can be replaced. The gyrator introduced by Tellegen [9] transforms a capacitor into an inductor by means of an active circuit, and it is used in integrated circuits, where a coil occupies a large area. In this case the inductor is a function of the circuit, and it does not require a magnetic field.

On the other hand, inductive responses have been found in many materials without any coil. Cole and Baker measured an inductive reactance in the membrane of the squid axon [10]. Hodgkin and Huxley explained it by the delayed change of the ionic conductances [11], and Mauro et al. obtained the equivalent circuit, with a natural frequency of oscillation [12]. Chua and Kang showed that the thermistor and the ionic channels are memristive systems with an inductive response to a small signal [13]. In semiconductor diodes the injected carriers need a time to spread through the base and increase its conductivity, and this delay produces an inductance [14]. In resonant tunneling diodes the charge of the quantum well needs a time to change, and this delay is represented by an inductance [15,16]. The memristors based on a Mott transition have an apparent inductive reactance without a magnetic field [17], and the heating of a conductor by the current also causes a reactance [18]. In a molecular memristor the inductance reaches 145 kH [19]. In electrochemistry, a large class of oscillators is explained by the combination of a fast process with a negative resistance and a slower process that makes the resistance positive at low frequency [20].

These observations belong to separate fields. We have shown that they have a common dynamical structure, which was called the chemical inductor [21], and that the equations of a two-variable oscillator already contain this element, so that no coil is needed [5]. The minimal artificial neuron requires a capacitor, a chemical inductor and a negative resistance, and the three components can be integrated in the physical response of a single device [22]. In a previous tutorial we explained the relation of the inductor to the potentiation of synapses in memristors [23].

Still, the inductor is often hidden. It is not visible in the device, because there is no coil, and it does not appear in the stationary current-voltage curve. In a model it is a variable with another name, such as a gate, a temperature, a coverage or an ionic concentration, and in the impedance it can be reported as a negative capacitance. For this reason several questions are frequent. What is the meaning of an inductance without a magnetic field? Is a large inductance favorable for the oscillation? Does a negative capacitance imply that the device oscillates?

The aim of this tutorial is to clarify these questions with a few basic ideas, and to provide a practical method to find which components of the oscillator are contained in a device. The main tool is the dynamic capacitance, which is the capacitance produced by a delayed conduction current [24]. The specific objective is to express the restoring force of the oscillator by a dynamic capacitance that can be measured, and to show why the position of the negative resistance reverses the effect of a larger capacitor. We consider the basic oscillator with a negative resistance and two variables, which contains the essential ideas.

We first describe the three components and the role of each one, and we distinguish the stationary point from the oscillation around it. Then we formulate the inductor as a delayed current, which leads to the chemical inductor, and we explain the damping, the threshold and the frequency of the oscillation. We obtain the conditions of stability from the poles of the impedance and the Nyquist plot, and we show how the local stability is related to the cycle. We derive the chemical inductor from the conductance of a material, we discuss the position of the negative resistance, and we explain the relation to the edge of chaos. Then we analyze a thyristor in detail, and we show examples in oxides, molecular crystals, ionic memristors, neurons and electrochemical reactions. Finally we summarize the method to analyze a device.

## II. THE THREE COMPONENTS OF THE OSCILLATOR

Let us consider the circuit of Fig. 1(a). The capacitor, the negative resistance and the inductive branch are connected in parallel between two external terminals, and a constant current $I_0$ is applied. We first describe the total voltage and currents. Then we explain the stationary point, in which the voltage and the currents are constant, and how the circuit leaves this point and oscillates around it. Finally we write the equations for the changes of the voltage with respect to the stationary point.

## A. The circuit and the negative resistance

We denote $V$ the voltage between the terminals, $C_m$ the capacitance, $I_n$ the current in the negative resistance and $I_L$ the current in the inductive branch. The arrows in Fig. 1(a) indicate the positive direction. The applied current is divided into the three branches, so that

$$C_m \frac{dV}{dt} = I_0 - I_n(V) - I_L \tag{1}$$

The voltage increases when the applied current is larger than the current that flows in the other two branches. The capacitance $C_m$ is the total capacitance between the terminals. It includes the capacitance of the device itself, such as that of the electrodes, the double layer or the membrane, and any capacitor that is added in parallel. In a neuron it is the capacitance of the membrane, while in the thyristor and in many other examples of this paper it is mainly the added capacitor.

The current $I_n(V)$ is a nonlinear function of the voltage. The resistance is first positive, then it is negative, and then it is positive again. There are two possible shapes [20], shown in Fig. 2. In the N shape [Fig. 2(a)] the current decreases when the voltage increases between the maximum and the minimum. There is a single current for each voltage, and a point in the negative region is selected by fixing the voltage. This is the case of the tunnel diode. In the S shape [Fig. 2(b)] the voltage decreases when the current increases. There is a single voltage for each current, and the point is selected by fixing the current. This is the case of the thyristor. In Secs. II to IV we use the N shape, in which the negative resistance is connected in parallel as in Fig. 1(a). The S shape is considered in Sec. V C.

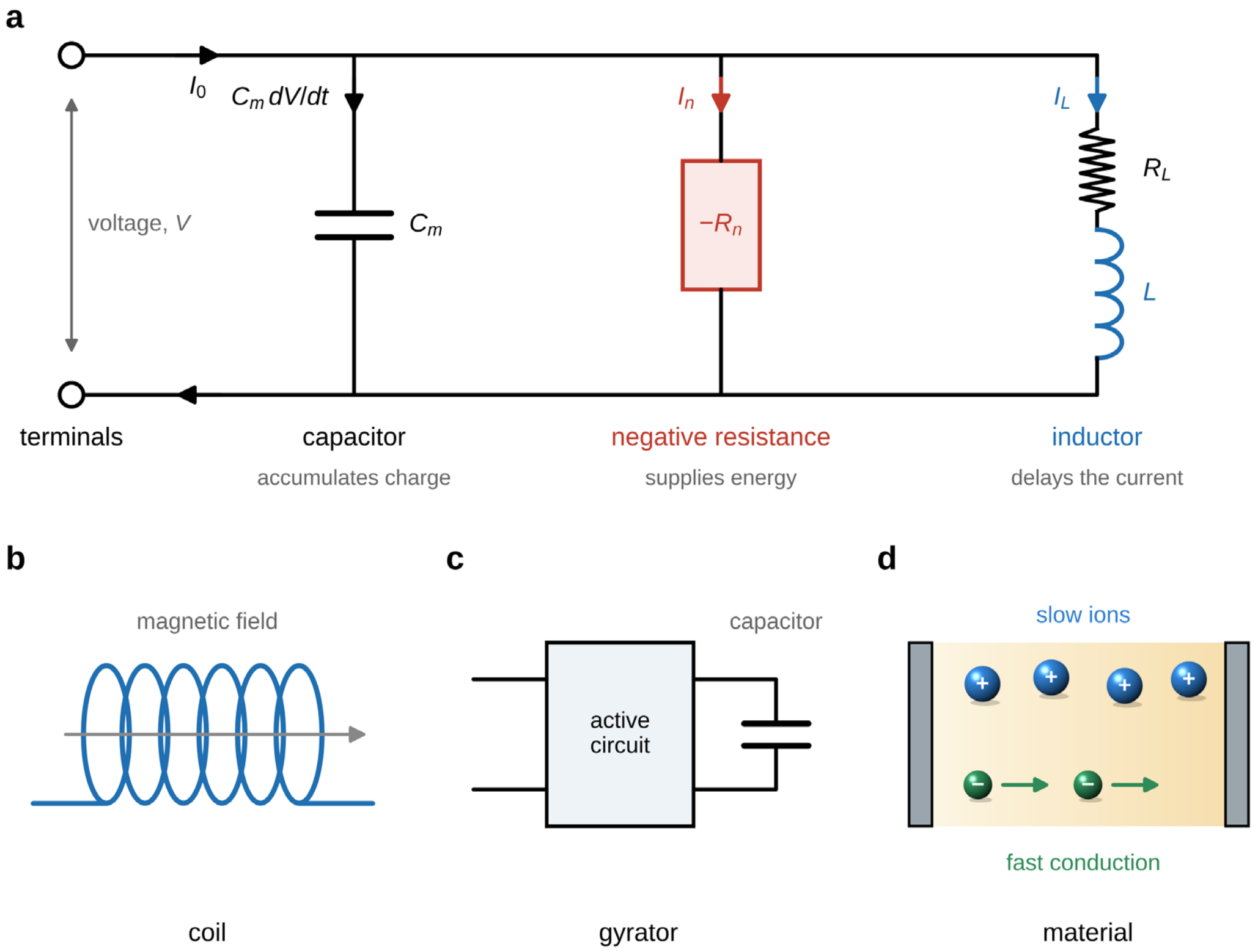

**FIG. 1.** Components of the oscillator. (a) Circuit formed by a capacitor, a negative resistance and an inductive branch, with the external terminals and the function of each component. The negative resistance is differential, and it describes the changes around a stationary point. The arrows indicate the applied current $I_0$ and the current of each branch. (b-d) Three realizations of the inductor. (b) A coil, based on the magnetic field. (c) A gyrator, which is an active circuit connected to a capacitor. (d) A material in which a slow variable, such as the ions, controls a fast conduction. This is the chemical inductor.

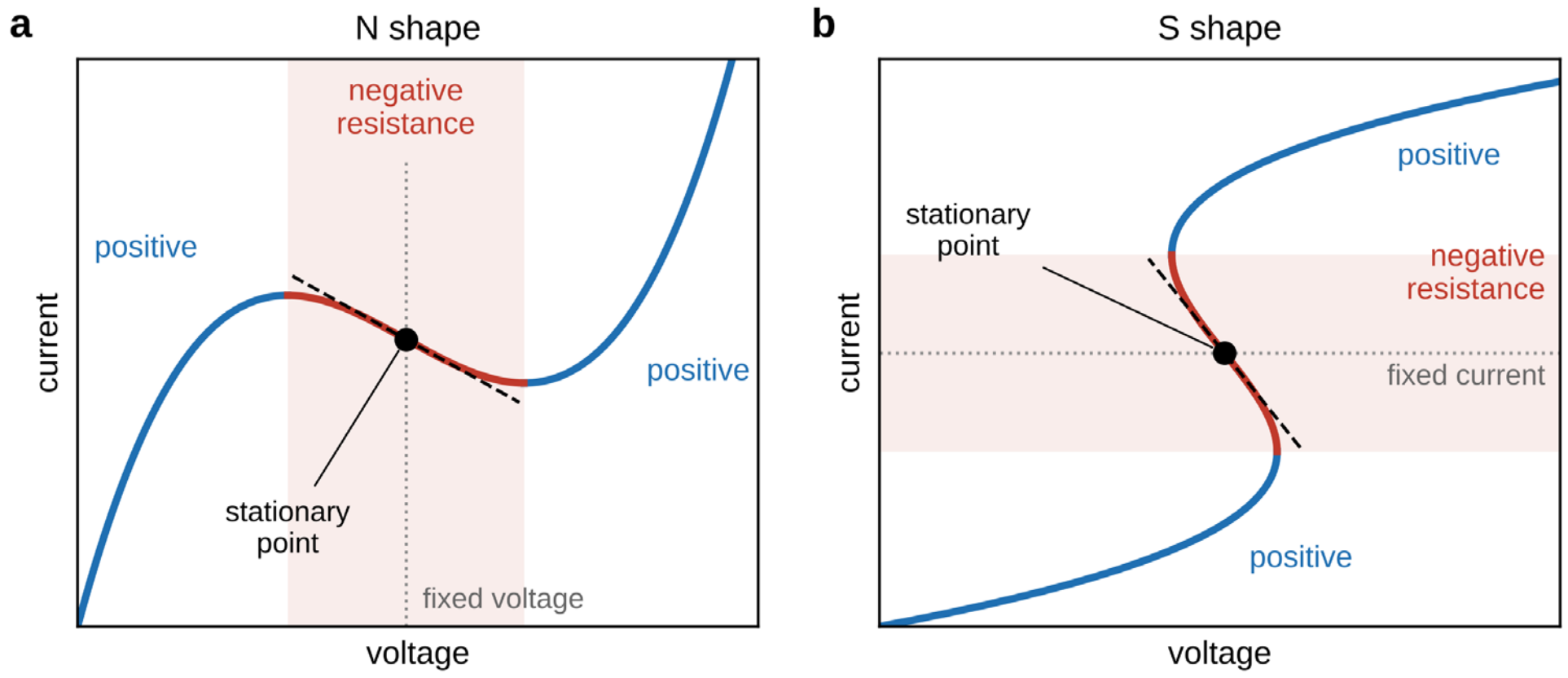

**FIG. 2.** Stationary current-voltage curves of an element with a region of negative resistance (red) between two regions of positive resistance (blue). (a) N shape. (b) S shape. The dotted line is the condition that selects the stationary point. The dashed line is the tangent at the stationary point, which has a negative slope.

It is important to note which quantity is negative. At any point of the curves in Fig. 2 the voltage and the current are positive, and their ratio is positive. The negative quantity is the slope, indicated by the dashed line. If the voltage increases by a small amount, the current decreases. The inverse of this slope is the differential resistance, $dV/dI$, which is different from the ratio $V/I$ of the total voltage and current. The differential resistance is negative, while the ratio is positive. It describes the changes of the voltage around a point of the curve. For this reason we must first determine the point, and then study the changes. In this paper negative resistance always means negative differential resistance.

## B. The stationary point and the oscillation

The stationary point is the state of the circuit in which the voltage and the currents do not change with time. The voltage has the value $V_0$ and the inductive current has the value $I_{L0}$. The capacitor does not take any current, and Eq. (1) gives

$$I_0 = I_n(V_0) + I_{L0} \tag{2}$$

The applied current determines the position of this point. We consider that it is in the negative region of the N curve, as in Fig. 2(a).

The existence of the stationary point does not mean that the circuit stays there. A pencil that stands on its tip is in equilibrium, but the smallest perturbation makes it fall. The stationary point can be stable or unstable. If it is stable, the voltage returns to $V_0$ after a perturbation [Fig. 3(a)]. If it is unstable, any small perturbation grows. The voltage leaves $V_0$, and in an oscillator it finally describes a cycle around it [Fig. 3(b)].

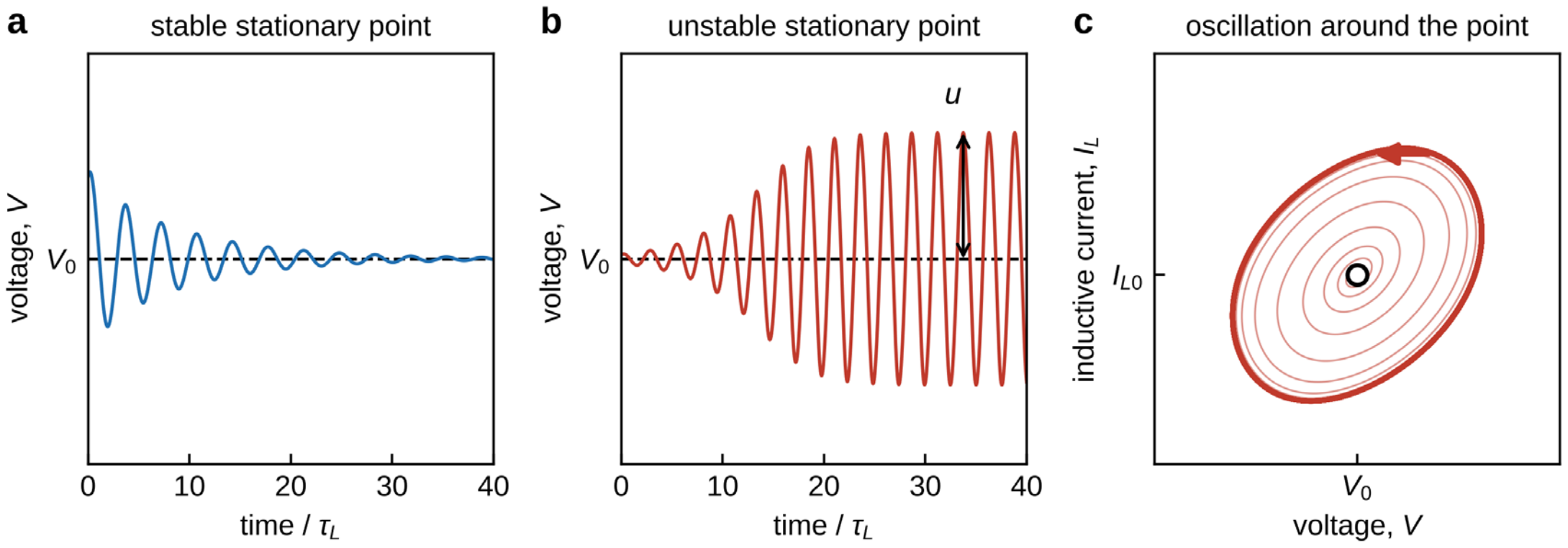

**FIG. 3.** The stationary point and the oscillation. The voltage and the current are in arbitrary units. (a) The point is stable, and the voltage returns to $V_0$ (dashed line). (b) The point is unstable. The voltage leaves $V_0$ and oscillates around it. $u$ is the distance to the stationary point. (c) The oscillation of (b) in the plane of the voltage and the inductive current. The thick line is the steady cycle, and the open point is the unstable stationary point. The curves are obtained from Eq. (1), with the N curve of Fig. 2(a) and the inductor of Sec. III, with $1/R_L = 5G_n$. The two cases have the same stationary point, and they differ only in the capacitance, $C_m = 1.25G_n\tau_L$ in (a) and $C_m = 0.7G_n\tau_L$ in (b).

Therefore we must distinguish the stationary point from the state of the oscillator.

During the oscillation the stationary point still exists, but the system is not in it. It is the center around which the system moves [Fig. 3(c)]. The voltage takes the value $V_0$ twice in each cycle, and it does not stop there, because at that moment the inductive current is different from $I_{L0}$. The two conditions are never satisfied at the same time.

The stationary point is the same in Figs. 3(a) and 3(b). It is determined by the applied current and the stationary curves, and it does not depend on the capacitor. The capacitor and the delay of the inductor determine whether the point is stable. Hence the stationary current-voltage curve alone does not indicate if a device oscillates.

If we change the capacitor gradually from the value of Fig. 3(a) to that of Fig. 3(b), there is a threshold at which the stationary point loses its stability and the oscillation appears. This qualitative change of the behavior, when a parameter crosses a critical value, is called a bifurcation. The transition from a stable point to an oscillation around it is the Hopf bifurcation, which is defined formally in Sec. IV C. The parameter can be the capacitor, the applied current or the negative resistance. The main question is thus to find the conditions of stability of the stationary point. We obtain them in Sec. III from the equations of the circuit, and in Sec. IV from the impedance. They are determined by the three components of the oscillator, which also give the frequency of the oscillation at the threshold.

## C. The changes with respect to the stationary point

We now measure the voltage from the stationary point,

$$u = V - V_0 \tag{3}$$

We denote $i = I_L - I_{L0}$ the change of the inductive current, and $i_n(u) = I_n(V_0 + u) - I_n(V_0)$ the change of the current in the negative resistance. At the stationary point the three quantities are zero, and in the oscillation they take positive and negative values. Subtracting Eq. (2) from Eq. (1) we obtain

$$C_m \frac{du}{dt} = -i_n(u) - i \tag{4}$$

The applied current does not appear in this equation, since its function is to determine $V_0$. When $u$ is small, the N curve can be replaced by the dashed line in Fig. 2(a), and the current through the negative resistance is

$$i_n = -\frac{u}{R_n} = -G_n u \tag{5}$$

where $R_n$ and $G_n = 1/R_n$ are positive. The slope of the N curve at the stationary point is the differential conductance, $dI_n/dV = -G_n$, and its inverse is the differential resistance of this element, $-R_n$. The minus sign in Eq. (5) means that the current decreases when the voltage increases. In a normal resistance the current is $u/R_n$, which discharges the capacitor and returns the voltage to $V_0$. Here the term $-i_n = G_n u$ in Eq. (4) has the sign of $u$, and it takes the voltage away from $V_0$ in both directions.

In order to see this effect we first consider the circuit without the inductor. It contains only the capacitor and the element, as an RC circuit with a nonlinear resistance. By Eq.

(1) without $I_L$, the current of the capacitor is $C_m \, dV/dt = I_0 - I_n(V)$. The applied current $I_0$ is constant, and it is indicated by the dotted line in Fig. 4. The curve is the current that the element takes. At $V_0$ the two are equal, the capacitor does not receive any current, and the voltage does not change. At any other voltage the difference flows to the capacitor or from it, and the voltage changes. Therefore the voltage can remain constant only at the points where the curve crosses the dotted line.

In a positive resistance [Fig. 4(a)], if the voltage is larger than $V_0$ the element takes more current than the applied one. The capacitor is discharged and the voltage decreases. If the voltage is smaller than $V_0$ the element takes less current, the capacitor is charged and the voltage increases. In both cases it returns to $V_0$.

In the negative resistance [Fig. 4(b)] the opposite occurs. If the voltage is slightly larger than $V_0$, the element takes less current. The current that is left charges the capacitor, and the voltage increases even more. If the voltage is slightly smaller than $V_0$, the element takes more current, the capacitor is discharged, and the voltage decreases even more. The voltage does not return to $V_0$ from either side.

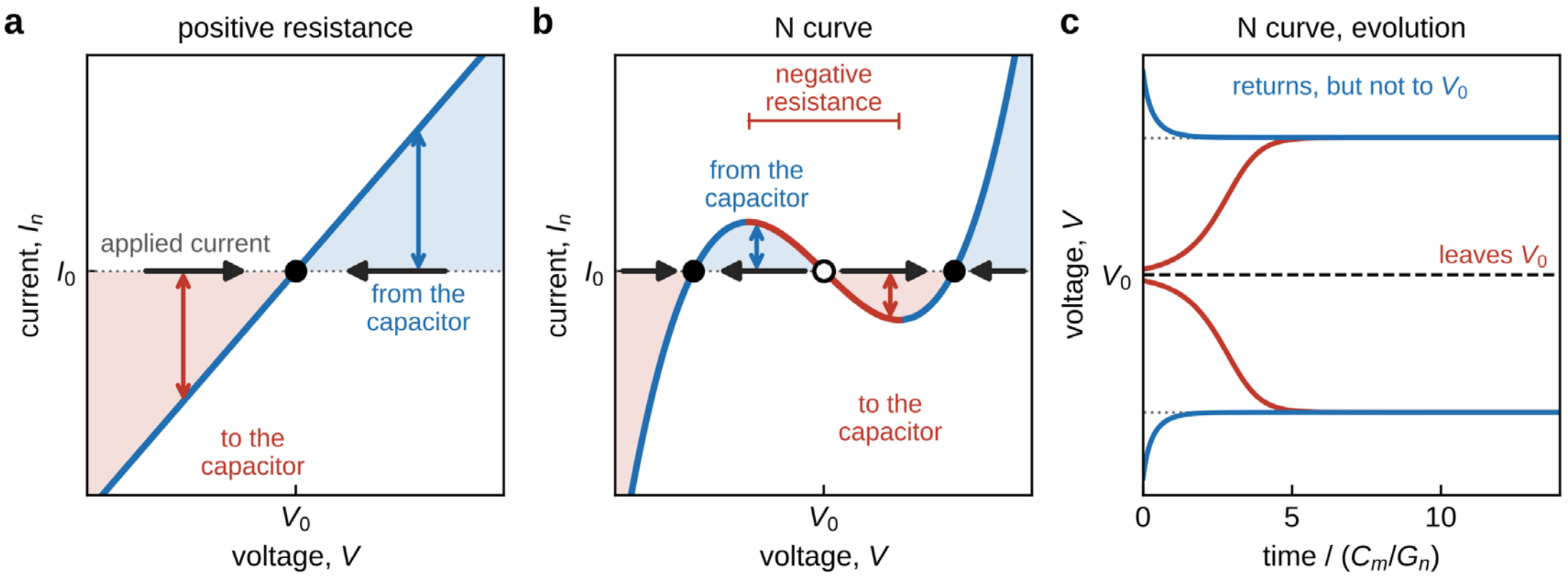

**FIG. 4.** Capacitor connected to a resistance, without inductor. The voltage and the current are in arbitrary units. (a) Positive resistance. (b) N curve of Fig. 2(a). The dotted line is the constant applied current $I_0$, and the curve is the current that the element takes. Where the curve is below the line (red area) the rest of the current charges the capacitor and the voltage increases. Where it is above the line (blue area) the capacitor is discharged and the voltage decreases. The horizontal arrows indicate the change of the voltage, the filled points are stable and the open point is unstable. (c) Voltage as a function of time for the N curve, when it starts close to $V_0$ (red) and far from it (blue).

Far from $V_0$ the slope is positive, and the curve crosses the dotted line again. Beyond this crossing the signs change. At large voltage the current is above the line and the voltage decreases, and at small voltage the current is below the line and the voltage increases. The voltage now comes back, but it does not arrive at $V_0$. It stops at the crossing, which is a stable point [Fig. 4(c)].

Equations (4) and (5) have different uses. The linear form, Eq. (5), is valid close to the stationary point, and it determines if the system stays there or leaves. The complete curve $i_n(u)$ determines what happens afterwards. When the voltage is far from $V_0$ the slope changes, and in the outer regions of Fig. 2(a) the resistance is positive and consumes energy. This nonlinearity limits the growth, and it determines the amplitude of the cycle, as we explain in Sec. IV F.

We conclude that the negative resistance connected to a capacitor is unstable. This instability does not require an inductor, but it does not produce an oscillation, since the voltage leaves $V_0$ and it remains at one of the outer points of Fig. 4(b). In order to oscillate the system needs a second variable that brings the voltage back to $V_0$ at a later time. This is the function of the inductor.

The result depends on two times, the time that the voltage needs to leave $V_0$ and the time that the inductor needs to respond. If the inductor responds first, its current compensates the negative resistance before the voltage leaves, and the stationary point is stable, as in Fig. 3(a). If the inductor responds late, the voltage leaves and then comes back, and the circuit oscillates, as in Fig. 3(b). We formulate this condition in Sec. III.

# III. THE INDUCTOR AS A DELAYED CURRENT

We have seen that the oscillator needs a current that brings the voltage back at a later time. We now describe the inductive branch by this property, the delay, and we show that a material can provide it without a coil. Then we relate the inductor to the capacitance that is measured in a device, and we explain how it determines the damping, the threshold and the frequency of the oscillation.

## A. Definition and the chemical inductor

We define the inductive branch by the equation

$$\tau_L \frac{di}{dt} = \frac{u}{R_L} - i \tag{6}$$

where $R_L$ is the resistance of the branch and $\tau_L$ is the relaxation time. When the voltage changes, the current does not take immediately the value $u/R_L$. It approaches this value in the time $\tau_L$. A coil of inductance $L$ in series with the resistance $R_L$ satisfies

$$L \frac{di}{dt} = u - R_L i \tag{7}$$

Equations (6) and (7) are identical, with the inductance

$$L = R_L \tau_L \tag{8}$$

Ladany already estimated the inductance of a junction diode in this way, where $\tau_L$ is the diffusion time of the carriers [14]. In resonant tunneling diodes the tunneling current is delayed by the charging of the quantum well, and the inductance obtained from microwave measurements follows the same relation [16]. The relation has a general validity. A delayed current with a single relaxation time that increases with the voltage, as in Eq. (6), is an inductor in series with a resistance. In the coil the delay is due to the magnetic field [Fig. 1(b)], in the gyrator it is due to the charge of a capacitor [Fig. 1(c)], and in a material it is due to a slow internal process [Fig. 1(d)]. The coil stores magnetic energy, and the other two do not, but the function in the oscillator is the same.

Let us return to the structure of the oscillator. The capacitor and the negative resistance produce an instability, and the third component must bring the voltage back. Equation (6) shows that this component does not need to be a coil. When the delayed current is produced by a slow internal process of a material, the component is called a chemical inductor [21], since its origin is not the magnetic field. The chemical inductor is thus a component that allows us to make oscillators without a coil, as we will demonstrate in Secs. V and VI.

In order to obtain the chemical inductor, consider that the conduction current $I_c$ depends on the voltage and on an internal variable $x$,

$$I_c = I_c(V, x) \tag{9}$$

The variable $x$ can be an ionic concentration, the coverage of a surface, a temperature or the fraction of open channels. It does not follow the voltage immediately. It evolves toward the steady-state value $x_{eq}(V)$ at the given voltage in the time $\tau_L$, as

$$\tau_L \frac{dx}{dt} = x_{eq}(V) - x \tag{10}$$

For a small change of the voltage the current has two parts. The first one is immediate, at constant $x$. The second one is $i = (\partial I_c / \partial x)\delta x$, where $\delta x$ is the change of the internal variable, and it is delayed. From Eq. (10) this current satisfies Eq. (6), with the resistance

$$\frac{1}{R_L} = \frac{\partial I_c}{\partial x} \frac{dx_{eq}}{dV} \tag{11}$$

and the inductance is $L = R_L \tau_L$. Therefore, if a slow variable of the material increases the current when the voltage increases, $R_L$ and $L$ are positive and we obtain the chemical inductor. The two equations are general, and for this reason the same element is found in ionic, electrochemical and semiconductor systems [21,25]. In Sec. V we obtain the inductor for the conductance, which is the most important case.

## B. Dynamic capacitance

The chemical inductor can be recognized by the capacitance that is measured in the material. Consider the conduction current of Eq. (9) at a stationary point, and apply a small voltage step $\Delta u$. As we have seen, the current has an immediate part and a delayed part $i$, which is due to the slow variable $x$. The delayed part is the current of the chemical inductor, and it is shown in Fig. 5(a). By Eq. (6), it increases during the time $\tau_L$ until it reaches the final value $\Delta u / R_L$.

If the slow variable responded immediately, this current would have the final value from the beginning, as indicated by the dashed line. Because of the delay there is a missing charge, which is the shaded area in Fig. 5(a), with the value $\tau_L \Delta u / R_L$. In a capacitor the voltage step produces an additional charge $C_m \Delta u$ that flows in the circuit. Here the charge is missing instead of being added, and the effect of the delay is that of a negative capacitance. The ratio of this charge to the voltage step is the dynamic capacitance [24],

$$C_{dyn} = -\frac{\tau_L}{R_L} \tag{12}$$

The dynamic capacitance is a property of the conduction current, while $C_m$ is the capacitance that stores the charge of the circuit, in the device or in the added capacitor. The two are measured together. In a measurement of impedance at the angular frequency $\omega$, the measured capacitance is

$$C_{meas}(\omega) = C_m - \frac{\tau_L/R_L}{1+\omega^2\tau_L^2} \tag{13}$$

At high frequency the delayed current does not respond and we obtain the capacitance $C_m$. At low frequency the measured capacitance is

$$C_{LF} = C_m - \frac{\tau_L}{R_L} \tag{14}$$

and it becomes negative if the dynamic capacitance is larger than $C_m$ in absolute value [Fig. 5(b)]. In this case the measured capacitance is zero at a frequency $\omega_z$, given by

$$\omega_z^2 = -\frac{C_{LF}}{C_m\tau_L^2} \tag{15}$$

We will see that this is the frequency at which the oscillation starts.

The negative capacitance at low frequency is thus the signature of the chemical inductor in a measurement. It has been reported in many materials and devices, often without relation to an inductor. The negative sign does not mean that the material stores a negative charge, but that the conduction current arrives late. The same delay produces an arc below the real axis in the impedance spectrum, as we show in Sec. IV E, and an inverted hysteresis in the current-voltage curve [22]. The three observations indicate the presence of a chemical inductor, and the impedance is the most direct one.

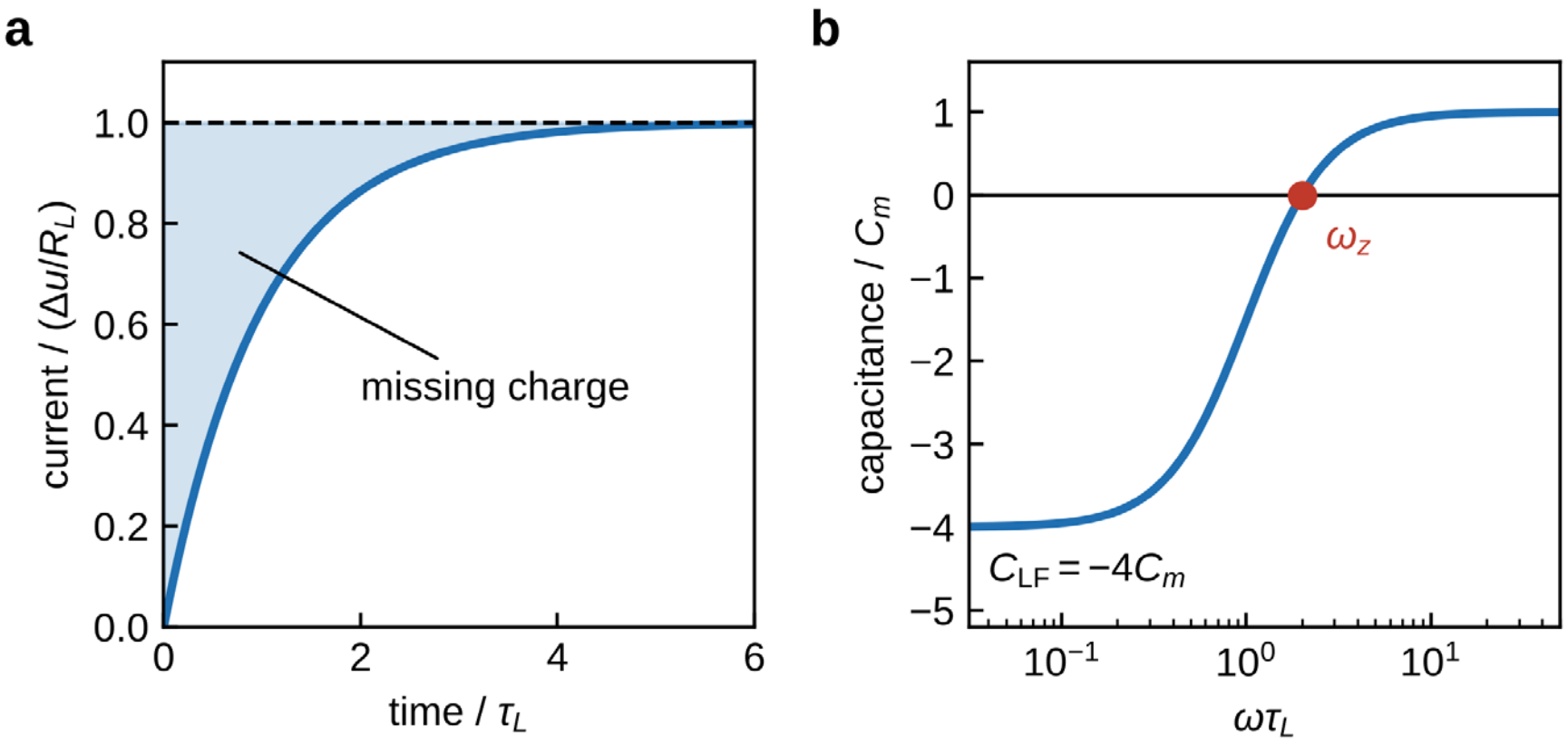

**FIG. 5.** The delayed current and the capacitance. (a) Delayed part $i$ of the conduction current, which is the current of the chemical inductor, after a voltage step $\Delta u$, Eq. (6). The dashed line is the current without delay. The shaded area is the missing charge. (b) Measured capacitance as a function of the frequency, Eq. (13), for $C_{LF} = -4C_m$. The point indicates the change of sign, at the frequency $\omega_z$ of Eq. (15).

## C. Restoring force and damping

We can now understand the function of each component. We combine Eqs. (4)–(6) in a single equation for a small voltage,

$$\frac{d^2u}{dt^2} + \gamma \frac{du}{dt} + \omega_0^2 u = 0 \tag{16}$$

This is the equation of a mass connected to a spring (Sec. S1 of the supplementary material), with the damping

$$\gamma = \frac{1}{\tau_L} - \frac{G_n}{C_m} \tag{17}$$

and the natural frequency $\omega_0$, given by

$$\omega_0^2 = \frac{1}{LC_m} - \frac{G_n}{\tau_L C_m} \tag{18}$$

The capacitor has the role of the mass, and the inductor is the spring. When the voltage moves away from the stationary point, the delayed current brings it back. The voltage does not stop at the stationary point, because the delayed current is still flowing, and it goes to the other side. Without the inductor there is no spring.

The damping contains two terms of opposite sign. The inductive branch has a resistance, which consumes energy and contributes the positive term $1/\tau_L$. The negative resistance supplies energy and contributes the negative term $-G_n/C_m$. The two terms are the rates of the two processes that we have described in Sec. II C, the response of the inductor and the departure of the voltage from the stationary point. The sign of $\gamma$ determines the evolution of the oscillation, which is shown in Fig. 6. We call the inverse of $\gamma$ the stability time, which can be obtained from the impedance [26], as we show in Sec. IV E. The amplitude of a small oscillation changes as $\exp(-\gamma t/2)$.

If the damping is positive, the oscillation decays [Fig. 6(a)]. The device behaves as a bell, which responds to a perturbation with its own frequency and returns to the stationary point. If the damping is zero a small oscillation neither decays nor grows in the linear approximation [Fig. 6(b)], and if it is negative any small perturbation grows. The growth stops because the slope of the N curve changes away from the stationary point, and a steady oscillation is reached [Fig. 6(c)]. The frequency is given mainly by the inductor and the capacitor, and the amplitude is given by the nonlinearity.

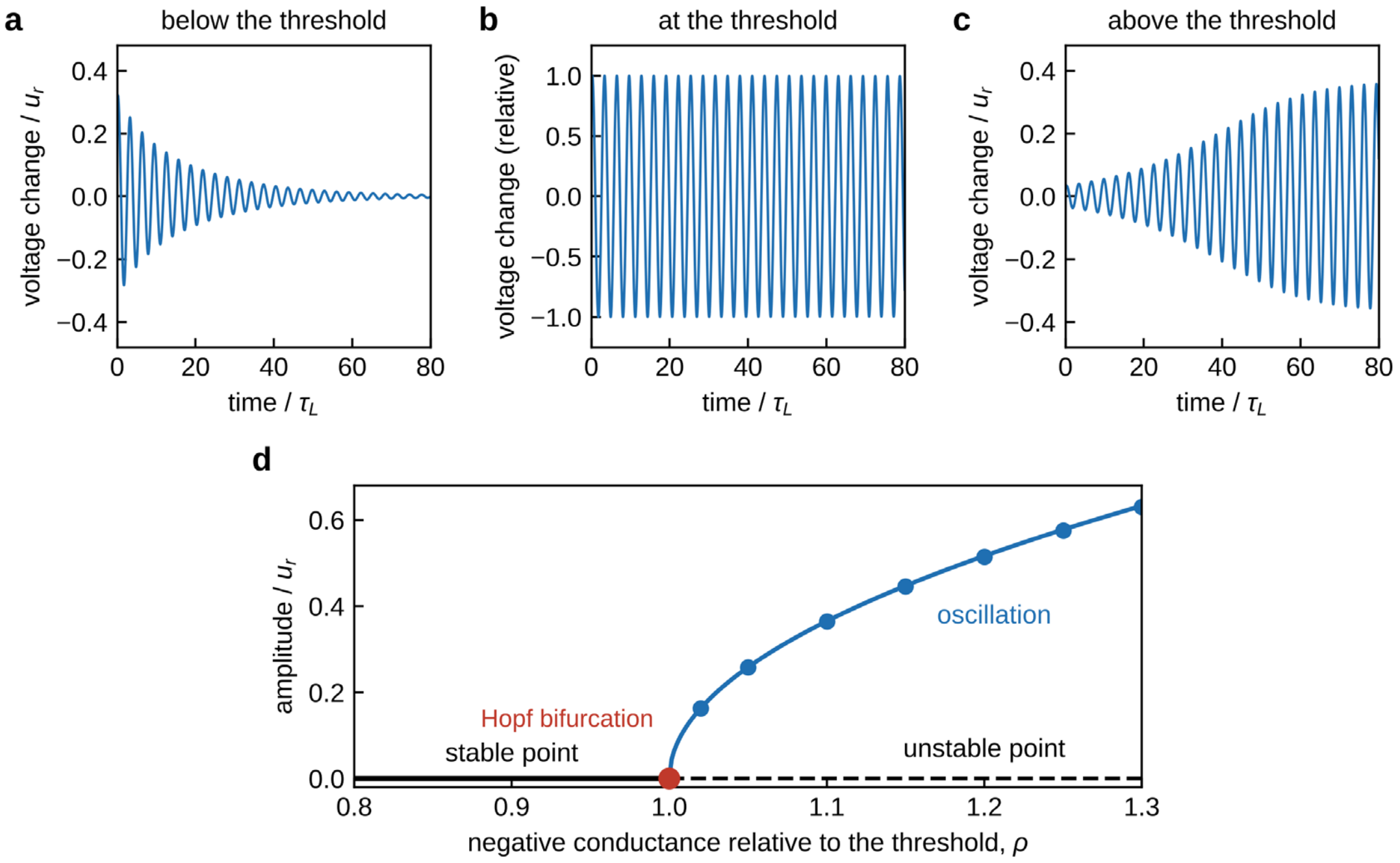

**FIG. 6.** Damping and bifurcation. (a-c) Voltage obtained from Eqs. (4) and (6) with $\eta = 5$ and $i_n = -(C_m/\tau_L)u(\rho - u^2/u_r^2)$, where $u_r$ is a reference voltage and $\rho = G_n\tau_L/C_m$ is the negative conductance relative to the threshold. (a) Below the threshold, $\rho = 0.9$. (b) At the threshold, $\rho = 1$, for a small oscillation that starts at $0.01u_r$, relative to its amplitude. (c) Above the threshold, $\rho = 1.1$. (d) Amplitude of the steady oscillation as a function of $\rho$. The points are the simulation, and the line is the square root law. The black line is the stationary point, which is stable below the threshold (solid) and unstable above it (dashed).

## D. Threshold and frequency of the oscillation

The change from decay to growth is the Hopf bifurcation that we introduced in Sec. II B. At the threshold the stationary point loses its stability, and the oscillation appears with a small amplitude that increases as the square root of the distance to the threshold [Fig. 6(d)]. In other systems the oscillation starts suddenly with a large amplitude, but the stationary point loses its stability under the same condition. The condition $\gamma = 0$ gives

$$G_n = \frac{C_m}{\tau_L} \tag{19}$$

This condition compares two times. Without the inductor the voltage leaves the stationary point in the time $C_m/G_n$ (Fig. 4), and the inductor responds in the time $\tau_L$. The stationary point is stable if the inductor responds before the voltage leaves, $\tau_L < C_m/G_n$, and the threshold occurs when the two times are equal, provided that the restoring coefficient in Eq. (18) is positive.

The angular frequency at the threshold, $\omega_H$, is obtained from Eq. (18),

$$\omega_H^2 = \frac{1}{LC_m} - \frac{1}{\tau_L^2} \tag{20}$$

This is the well-known resonance of the $LC_m$ circuit with the correction of the resistance. Using Eqs. (8) and (14) it takes the form

$$\omega_H = \frac{1}{\tau_L}\sqrt{-\frac{C_{LF}}{C_m}} \tag{21}$$

The frequency is real only if $C_{LF}$ is negative. Hence the inductor of an oscillator must produce a negative dynamic capacitance that exceeds the capacitance $C_m$. Furthermore, Eq. (21) is the frequency $\omega_z$ of Eq. (15). At the threshold the oscillation occurs at the frequency at which the measured capacitance changes sign, since the current that charges the capacitor is then compensated by the delayed current. This agrees with the general condition of zero reactance [8], and with the method of Koper, who identified the Hopf bifurcation by the zeros of the impedance or the admittance [20], as we explain in Sec. IV E. It has been observed in a thyristor [27], as we discuss in Sec. VI. The frequency $\omega_z$ is found at any stationary point with a negative $C_{LF}$, also without oscillation, and $\omega_H$ is its value at the threshold.

In the example of Fig. 5(b) the low-frequency capacitance is $-4C_m$, and the frequency is $2/\tau_L$. The simulation of the complete nonlinear equations in Fig. 6(c) gives $2.00/\tau_L$. The two quantities in Eq. (21), the relaxation time and the ratio of the capacitances, are obtained from an impedance spectrum, without knowledge of the internal mechanism.

## E. The strength of the inductor

It may seem that a large inductance is favorable for the oscillation, but the inductance alone does not indicate the effect of the inductor in the circuit. By Eq. (8), $L$ increases with $R_L$, while the current of the inductive branch becomes smaller. The useful quantity is the ratio of the dynamic capacitance to the capacitance $C_m$ of the circuit,

$$\eta = -\frac{C_{dyn}}{C_m} = \frac{\tau_L}{R_L C_m} \tag{22}$$

We call $\eta$ the strength of the inductor. In terms of this parameter Eq. (21) becomes

$$\omega_H = \frac{\sqrt{\eta - 1}}{\tau_L} \tag{23}$$

The oscillation requires $\eta > 1$, that is, a negative capacitance at low frequency. If the inductor is weak, $\eta < 1$, the negative resistance takes the system away from the stationary point without a return, and there is no oscillation around it. In Figs. 5 and 6 we have $\eta = 5$.

A strong inductor is necessary but it is not sufficient. A negative capacitance at low frequency is found in many devices that do not oscillate. The negative resistance is a separate requirement, Eq. (19). Therefore a negative capacitance indicates that the device contains an inductor, and not that it is an oscillator.

# IV. IMPEDANCE AND STABILITY

In engineering the stability of a circuit is usually analyzed by the poles and zeros of its transfer function and by the Nyquist plot. For the oscillator the transfer function is the impedance, which is a quantity that can be measured. We first calculate the impedance of the oscillator. Then we obtain the conditions of stability from the poles, we show that they are the same as those of the Jacobian matrix, and we give the formal definition of the Hopf bifurcation. We describe the spectra in the Nyquist plot. Finally we explain the relation between the local stability and the cycle.

## A. The impedance of the oscillator

We apply a small perturbation of the applied current around the stationary point, and we calculate the perturbation of the voltage. The circumflex denotes the small amplitude of each quantity. We consider the perturbations $i_0 = \hat{\imath}_0 \exp(st)$, $u = \hat{u}\exp(st)$ and $i = \hat{\imath}\exp(st)$, where $s$ is the complex frequency. In a measurement $s = j\omega$, where $j$ is the imaginary unit. The impedance is the ratio

$$Z(s) = \frac{\hat{u}}{\hat{\imath}_0} \tag{24}$$

The time derivative is replaced by $s$. With the perturbation of the applied current, Eqs. (4) and (5) give

$$sC_m\hat{u} = \hat{\imath}_0 + G_n\hat{u} - \hat{\imath} \tag{25}$$

and Eq. (6) gives

$$s\tau_L\hat{\imath} = \frac{\hat{u}}{R_L} - \hat{\imath} \tag{26}$$

From these two equations we obtain

$$\frac{1}{Z(s)} = sC_m - G_n + \frac{1}{R_L(1+s\tau_L)} \tag{27}$$

The three terms are the capacitor, the negative resistance and the inductor. Using the damping $\gamma$ and the natural frequency $\omega_0$ of Eqs. (17) and (18), the impedance takes the form

$$Z(s) = \frac{1}{C_m}\frac{s+1/\tau_L}{s^2+\gamma s+\omega_0^2} \tag{28}$$

The denominator is Eq. (16) with the time derivative replaced by $s$. Therefore the impedance contains the complete information about the small oscillations of the circuit. This impedance is common to many electrochemical, neuronal and semiconductor systems with two variables [25].

## B. Poles and conditions of stability

The poles are the values of $s$ at which the denominator of Eq. (28) is zero,

$$s_{\pm} = -\frac{\gamma}{2} \pm \sqrt{\frac{\gamma^2}{4} - \omega_0^2} \tag{29}$$

At a pole the impedance is infinite, and the voltage can change while the applied current is constant. The poles thus describe the free evolution of the circuit. A small perturbation evolves as $\exp(st)$. The real part of the pole is the rate of growth or decay, and the imaginary part is the frequency. The stationary point is stable if the two poles have a negative real part, that is, if they are in the left half of the complex plane. This gives two conditions of stability,

$$\gamma > 0 \tag{30}$$

$$\omega_0^2 > 0 \tag{31}$$

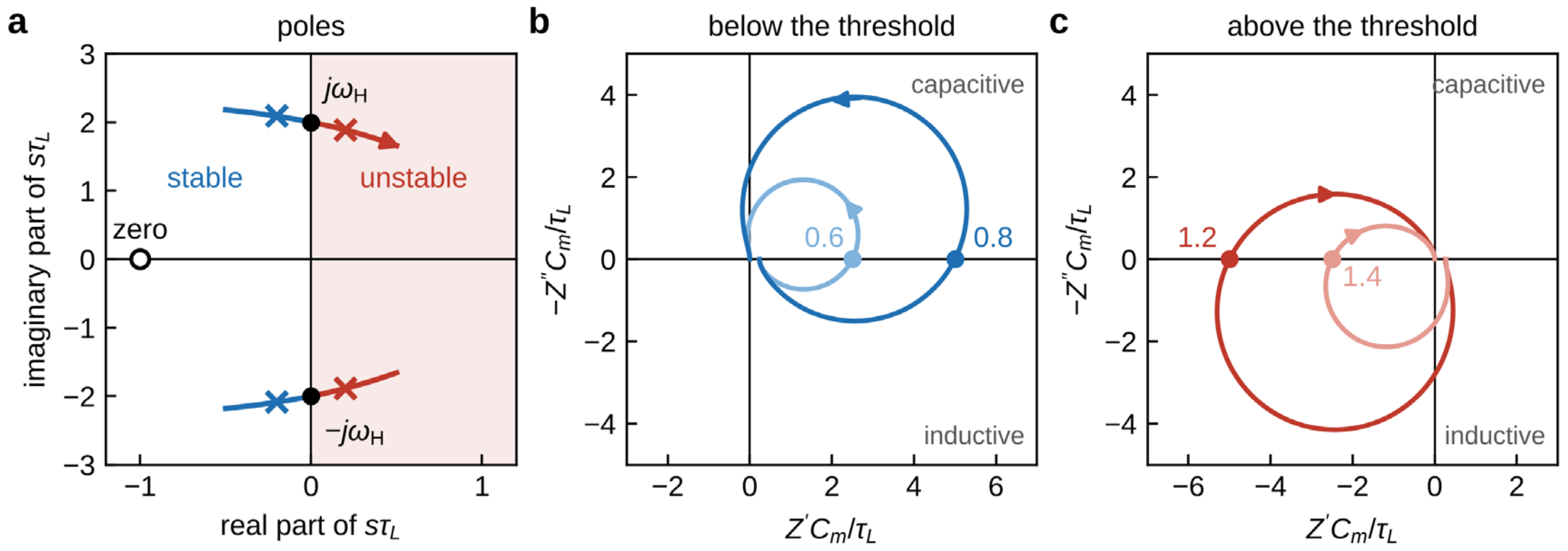

**FIG. 7.** Impedance and stability of the oscillator, calculated from Eq. (28) with $\eta = 5$. (a) Poles in the complex plane when the negative conductance relative to the threshold, $\rho = G_n\tau_L/C_m$, increases from 0 to 2. The crosses are $\rho = 0.6$ (blue) and $\rho = 1.4$ (red), and the black points are the Hopf bifurcation, $\rho = 1$. The open point is the zero of the impedance. (b) Nyquist plot below the threshold and (c) above the threshold, for the values of $\rho$ indicated. The arrows show the direction of increasing frequency. The spectra in (c) are the linear calculation at the unstable point. The points are the intercepts with the real axis, Eq. (42), at the frequency $\omega_z$.

These conditions can also be obtained from the Jacobian matrix, which is the usual method in the theory of dynamical systems [25]. Close to the stationary point the oscillator is described by two linear equations for $u$ and $i$, Eq. (4) with Eq. (5), and Eq. (6). The coefficients of these equations form the Jacobian matrix

$$J = \begin{pmatrix} \frac{G_n}{C_m} & -\frac{1}{C_m} \\ \frac{1}{R_L\tau_L} & -\frac{1}{\tau_L} \end{pmatrix} \tag{32}$$

The first row is the equation of the voltage and the second row is the equation of the inductive current. The elements of the diagonal are the rates at which each variable changes by itself. The voltage leaves the stationary point with the rate $G_n/C_m$, and the inductive current relaxes with the rate $1/\tau_L$. The sum of the two elements is the trace $T_J$ of the matrix,

$$T_J = \frac{G_n}{C_m} - \frac{1}{\tau_L} = -\gamma \tag{33}$$

and the determinant $D_J$ is

$$D_J = \frac{1}{\tau_L C_m}\left(\frac{1}{R_L} - G_n\right) = \omega_0^2 \tag{34}$$

The evolution of a perturbation is given by the eigenvalues $s$ of the matrix, which satisfy the equation

$$s^2 - T_J s + D_J = 0 \tag{35}$$

This is the denominator of the impedance, Eq. (28). Hence the poles of the impedance are the eigenvalues of the Jacobian matrix. The conditions (30) and (31) are the same as $T_J < 0$ and $D_J > 0$. The trace is the difference between the rate at which the voltage leaves the stationary point and the rate at which the inductor responds. Its change of sign is the comparison of the two times in Sec. III D.

The zero of the impedance, $s = -1/\tau_L$, also has a physical meaning. It is the pole of the admittance $1/Z$, and it determines the stability when the voltage is fixed instead of the current [28]. With the inductor of Eq. (6) $\tau_L$ is positive, and the point is stable at fixed voltage. In the S shape $\tau_L$ is negative, as we will see in Sec. V C, and the point is unstable at fixed voltage, but it can be stable at fixed current. This is the reason for the two ways of selecting the stationary point in Fig. 2. The oscillations at fixed voltage require a resistance in series with the device, and they start when the total impedance is zero at a finite frequency [20,25].

## C. Definition of the Hopf bifurcation

We can now give a formal definition of the bifurcation that we introduced in Sec. II B. Let $p$ be the parameter that is changed, such as the negative conductance, the capacitance or the applied current, and let $p_H$ be its critical value. Below the critical value the eigenvalues of the stationary point are two complex conjugate numbers with a negative real part, which is $T_J/2$. There is a Hopf bifurcation at $p = p_H$ if the two eigenvalues cross the imaginary axis at a finite frequency [29]. This requires three conditions,

$$T_J(p_H) = 0 \tag{36}$$

$$D_J(p_H) > 0 \tag{37}$$

$$\frac{dT_J}{dp}(p_H) \neq 0 \tag{38}$$

At the critical value the eigenvalues are $s = \pm j\omega_H$, with $\omega_H^2 = D_J$ [Fig. 7(a)], and a small periodic orbit around the stationary point appears on one side of the critical value. The stability of this orbit is determined by the nonlinear terms, through the first Lyapunov coefficient, which must be different from zero [29].

## D. Interpretation and types of bifurcation

We now explain the meaning of the three conditions in the circuit, and we show the types of bifurcation with some examples. The first condition, Eq. (36), is the balance between the instability and the inductor. The negative resistance takes the voltage away from the stationary point at the same rate at which the inductor responds, so that the damping is zero. This is the condition $G_n = C_m/\tau_L$ of Eq. (19).

The second condition, Eq. (37), means that there is a restoring force. When the voltage leaves the stationary point the delayed current brings it back, as a spring, and the system turns around the point instead of moving away in one direction. At the threshold it is the condition of a strong inductor, $\eta > 1$, and it gives the frequency of Eq. (21).

The third condition, Eq. (38), means that the change of the parameter really takes the system from one situation to the other. On one side of the critical value the inductor responds before the voltage leaves, and the point is stable, as in Fig. 3(a). On the other side it responds too late, and the point is unstable, as in Fig. 3(b). For the negative resistance this condition is always satisfied, since $dT_J/dG_n = 1/C_m$.

Figure 8(a) shows the conditions in the plane of the trace and the determinant. When the negative resistance increases, the stationary point moves along a straight line. If the inductor is strong the line crosses the vertical axis, where $T_J = 0$. This is the Hopf bifurcation.

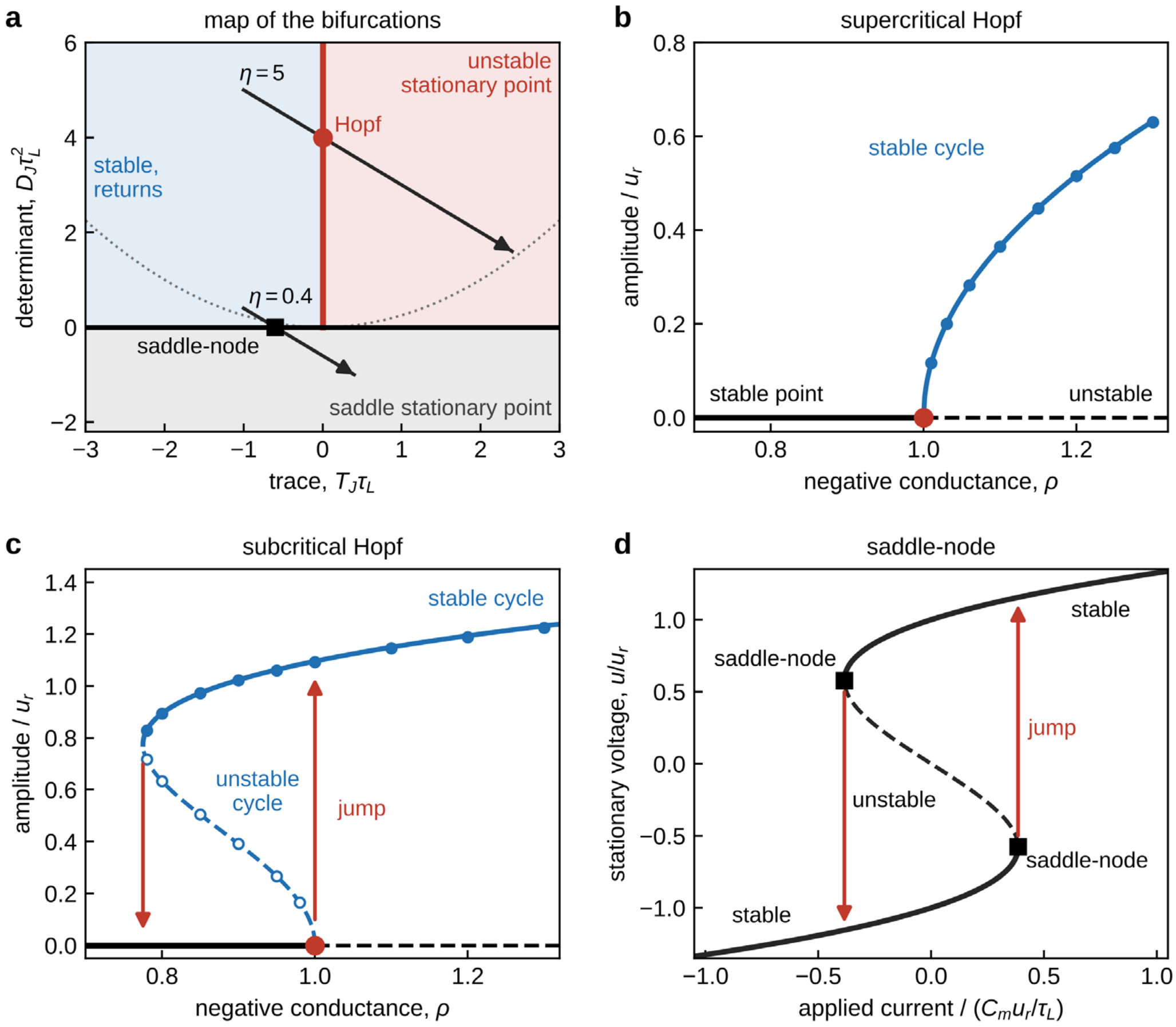

**FIG. 8.** Types of bifurcation. (a) Plane of the trace and the determinant. The arrows are the change of the stationary point when $\rho = G_n\tau_L/C_m$ increases, for a strong inductor, $\eta = 5$, and a weak inductor, $\eta = 0.4$. Above the dotted line the eigenvalues are complex. (b) Supercritical and (c) subcritical Hopf bifurcation for $\eta = 5$, in the oscillator of Ref. [30]. The amplitude of the cycle is represented as a function of the negative conductance. The points are the simulation and the blue lines are the approximation for a sinusoidal oscillation. (d) Saddle-node bifurcation for $\eta = 0.4$. The stationary voltage is represented as a function of the change of the applied current. In (b-d) solid lines are stable states or cycles and dashed lines are unstable, and the red arrows are the jumps.

The three conditions are obtained from the linear equations, and they indicate that a cycle appears. The nonlinearity of the current-voltage curve determines the type of cycle. The two types are found in the oscillator that forms the network called the oscillator hydra [30]. It has the same components as our circuit, and the current of the negative resistance is $i_n = -G_n u - bu^3 + cu^5$. For this symmetric current, and a linear inductive branch, the type of bifurcation is given by the sign of $b$.

If $b$ is negative, the nonlinearity limits the growth from the beginning. The cycle is stable and its amplitude increases gradually from zero [Fig. 8(b)]. This is the supercritical bifurcation, and it is the case of the cubic curve of Fig. 6(d).

If $b$ is positive, the negative conductance first increases with the voltage, and the growth is limited only at large amplitude, by the last term. This is the subcritical bifurcation [Fig. 8(c)]. At the threshold the oscillation starts suddenly with a large amplitude. When the negative resistance decreases, the oscillation does not stop at the threshold but at a smaller value. Between the two values the device can be either at rest or oscillating, and the two states are separated by an unstable cycle. A perturbation smaller than this cycle disappears, and a larger one grows to the stable oscillation. In the oscillator hydra this property is used to store a memory [30]. In an impedance measurement the Hopf bifurcation, of both types, is given by the poles at a finite frequency [20,25].

What is the role of the inductor in the two cases? During the oscillation the voltage covers a part of the N curve, and the effect of the negative resistance is given by the average of its conductance over the cycle, with the weight of Eq. (49). For a sinusoidal oscillation of amplitude $A$ the average is

$$\bar{G}_n(A) = G_n + \frac{3b}{4}A^2 - \frac{5c}{8}A^4 \tag{39}$$

The amplitude is stationary when

$$\bar{G}_n(A) = \frac{C_m}{\tau_L} \tag{40}$$

This is the comparison of the two times in Sec. III D, but now for a cycle of finite amplitude. The negative resistance takes the voltage away in the time $C_m/\bar{G}_n$, and the inductor responds in the time $\tau_L$. The inductor establishes the limit $C_m/\tau_L$, which is the same for all the amplitudes. The negative resistance determines how the amplitude approaches this limit.

In the supercritical case the average conductance decreases when the amplitude grows. Above the threshold the inductor responds too late and the oscillation grows, but the voltage leaves more slowly as the amplitude increases. The growth stops when the two times are equal. In the subcritical case the average conductance first increases with the amplitude. Below the threshold the inductor responds in time to a small perturbation, and the voltage returns to the stationary point. For a large perturbation the voltage leaves faster, the same inductor is late, and the oscillation is maintained. The unstable cycle is the amplitude that separates the two situations.

Hence the inductor determines the threshold and the frequency in both cases, and it brings the voltage back in each cycle. The type of bifurcation is determined by the nonlinearity of the negative resistance. In the S-type devices the nonlinearity is in the inductive branch, and the inductor also participates in the type of bifurcation.

If the determinant becomes zero instead of the trace, there is a different bifurcation. In Fig. 8(a) this occurs when the inductor is weak, and the line crosses the horizontal axis. A single real eigenvalue crosses the origin, and the perturbation grows without oscillation. By Eq. (34) the determinant is zero when $G_n = 1/R_L$, which is the turning point of the stationary current-voltage curve, where the resistance at zero frequency changes sign. At this point a stable and an unstable stationary point meet and disappear, and the voltage jumps to another stationary point [Fig. 8(d)]. This is the saddle-node bifurcation. It produces a switch between two stationary states, and not an oscillation.

When the negative resistance increases, the Hopf bifurcation, at $G_n = C_m/\tau_L$, is found before the saddle-node if $\eta > 1$, which is the condition of a strong inductor in Sec. III E. Hence an oscillator needs a negative resistance that is sufficient to change the sign of the damping, but smaller than the one that eliminates the restoring force.

## E. The Nyquist plot

The impedance is usually represented in the Nyquist plot, $-Z''$ as a function of $Z'$, where $Z = Z' + jZ''$. The spectra of the oscillator are shown in Figs. 7(b) and 7(c). Above the horizontal axis the response is capacitive, and below the axis it is inductive. At low frequency the spectrum starts at the differential resistance of the stationary curve,

$$Z(0) = \left(\frac{1}{R_L} - G_n\right)^{-1} \tag{41}$$

and the chemical inductor produces the arc below the axis. At high frequency the capacitor dominates and the impedance goes to zero. Between these limits the spectrum crosses the real axis. This occurs when the measured capacitance is zero, at the frequency $\omega_z$ of Eq. (15), which does not depend on the negative resistance. At this frequency the impedance is

$$Z(\omega_z) = \frac{1}{\gamma C_m} \tag{42}$$

Therefore the intercept with the real axis gives directly the damping. The product of the intercept and the capacitance is the stability time $1/\gamma$. Since $\gamma = -T_J$, the measurement of the impedance provides the trace of the Jacobian matrix. When the negative resistance increases, the intercept moves to the right and the spectrum becomes larger [Fig. 7(b)]. At the threshold the intercept is infinite, and above the threshold it appears on the negative side [Fig. 7(c)]. This change of the spectrum is the diagnostic of the Hopf bifurcation in the recipe to make a spiking neuron [22,25]. In all the spectra of Fig. 7 the resistance at zero frequency is positive, and the negative resistance is observed only at higher frequencies. Koper and Sluyters called this situation a hidden negative resistance [20,25].

Koper formulated the conditions of the bifurcations directly from the impedance [20]. At a bifurcation a small perturbation does not decay or grow, and it remains as a sine wave. If we excite the device at the frequency of this wave the response is infinite. The frequency is $\omega_H$ in the Hopf bifurcation and zero in the saddle-node. Let $Y = 1/Z$ be the admittance. If the applied current is constant, the Hopf bifurcation requires

$$Y(\omega_H) = 0 \tag{43}$$

and the saddle-node bifurcation requires

$$Y(0) = 0 \tag{44}$$

These conditions are the same as those of the trace and the determinant. By Eq. (42) the admittance at $\omega_z$ is $\gamma C_m$. It is zero when the trace is zero, and then $\omega_z = \omega_H$. By Eq. (41) the admittance at zero frequency is $1/R_L - G_n$, which is zero when the determinant is zero.

If the applied voltage is constant and there is a resistance in series with the device, the conditions apply to the total impedance $Z_T$, which includes this resistance. The Hopf bifurcation requires

$$Z_T(\omega_H) = 0 \tag{45}$$

and the saddle-node bifurcation requires

$$Z_T(0) = 0 \tag{46}$$

In this case $\omega_H$ is the frequency at which the spectrum passes through the origin. The conditions are very practical, since the series resistance only displaces the spectrum along the real axis. If the spectrum of the device crosses the negative real axis, the distance from the crossing to the origin is the resistance that produces the bifurcation. In the reduction of indium Koper obtained in this way the resistance at which the oscillations start, in agreement with the direct observation [20].

Above the threshold the device oscillates, and the impedance of the stationary point cannot be measured at constant current. The spectra of Fig. 7(c) are the result of the calculation. In an experiment we approach the threshold from the stable side, and the growth of the intercept indicates the distance to the oscillation.

In Fig. 7(b) the poles are in the left half of the plane, and the point is stable, but at high frequency the spectrum enters the region of negative $Z'$. The negative resistance is present, although it is not sufficient to produce the oscillation. This situation is called the edge of chaos in the theory of memristors, and we explain it in Sec. V F.

## F. From the local stability to the cycle

The conditions of stability that we have obtained are local. They describe the vicinity of the stationary point, and they indicate if the system stays there or leaves. They do not indicate where the system goes. The cycle is a property of the complete N curve, and it is determined by a different condition, which we obtain now. When the voltage change is not small, Eqs. (4) and (6) give

$$\frac{d^2u}{dt^2} + \gamma(u)\frac{du}{dt} + \frac{1}{\tau_L C_m}\left[\frac{u}{R_L} + i_n(u)\right] = 0 \tag{47}$$

This equation has the same form as Eq. (16), but the damping depends on the voltage,

$$\gamma(u) = \frac{1}{\tau_L} + \frac{1}{C_m}\frac{di_n}{du} \tag{48}$$

At the stationary point the slope is $di_n/du = -G_n$, and we recover the damping $\gamma$ of Eq. (17). It is a type of van der Pol equation [7]. Figure 9(a) shows the damping along the voltage. Above the threshold it is negative in the central region, where the circuit receives energy. This is the energy of the equivalent mass and spring. In the outer regions the slope of the N curve changes, the damping is positive, and the circuit loses energy.

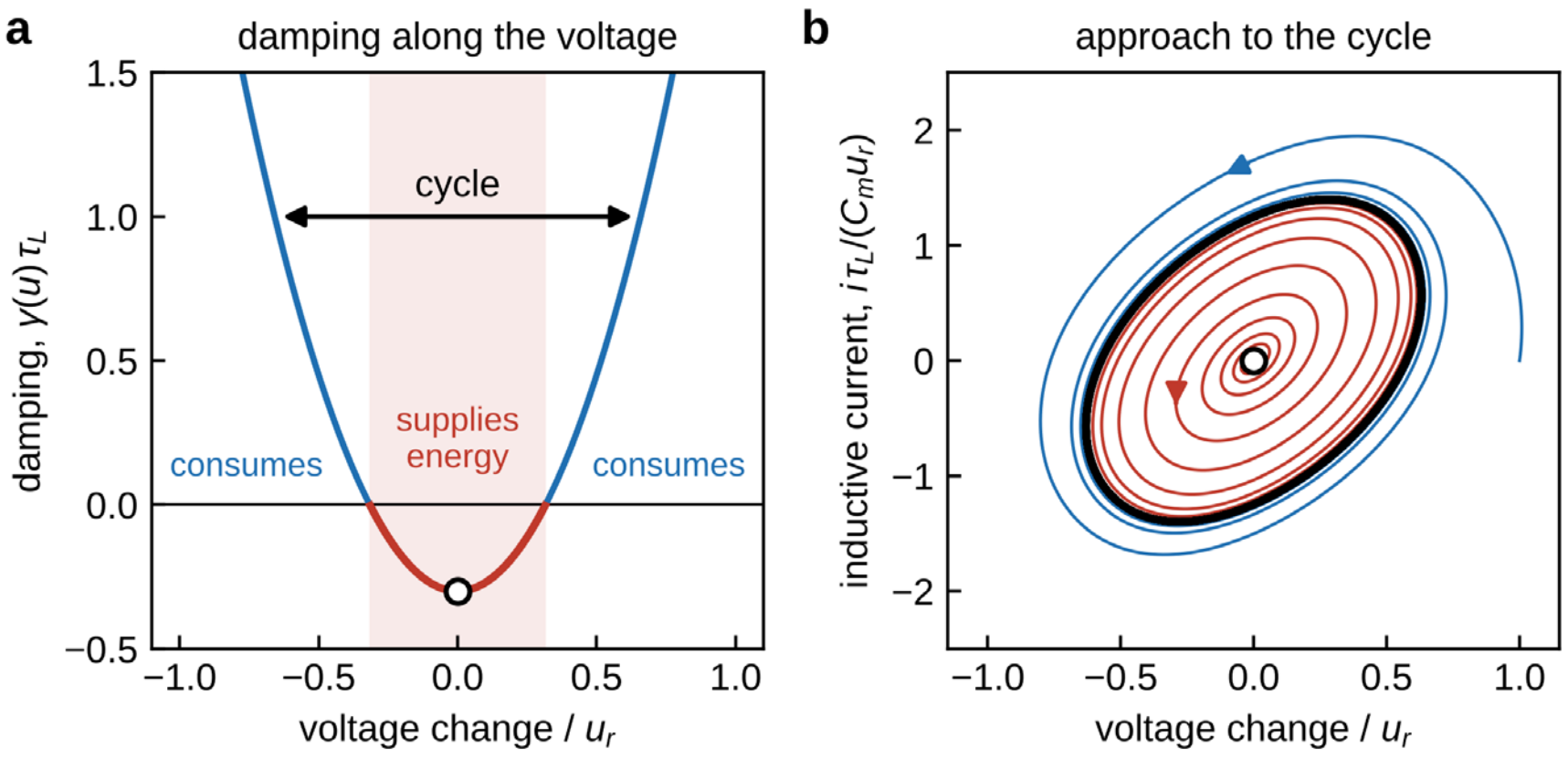

**FIG. 9.** From the local stability to the cycle, for the model of Fig. 6 with $\rho = 1.3$ and $\eta = 5$. (a) Damping as a function of the voltage, Eq. (48). It is negative in the central region (red) and positive in the outer regions (blue). The open point is the stationary point, and the arrow is the range of voltage of the cycle. (b) Trajectories in the plane of the voltage and the inductive current. They start close to the stationary point (red) and far from it (blue), and they arrive at the same cycle (black).

In each cycle the voltage crosses the two regions. A small oscillation remains in the central region and it grows. A very large oscillation is most of the time in the outer regions and it decreases. Between them there is one amplitude at which the energy received is equal to the energy lost, and the oscillation is maintained. If we multiply Eq. (47) by $du/dt$ and integrate over a period, the second derivative and the restoring force do not contribute, because they return to the same value. The condition of the cycle is therefore

$$\oint \gamma(u) \left(\frac{du}{dt}\right)^2 dt = 0 \tag{49}$$

This is the relation between the point and the cycle. The local condition is the sign of the damping at the stationary point, $\gamma(0)$. The condition of the cycle is that the average of the damping along the complete trajectory, weighted by $(du/dt)^2$, is zero. Equation (49) is satisfied by any cycle, stable or unstable. At the Hopf bifurcation the two conditions coincide, since the cycle has a vanishing size.

When the negative resistance increases, $\gamma(0)$ becomes more negative, and the cycle must extend further into the outer regions to compensate it. Close to the threshold, and for the cubic curve of Fig. 6, the amplitude of the cycle is approximately twice the half width of the region of negative damping, which gives the square root law of Fig. 6(d) (Sec. S1 of the supplementary material).

Figure 10 shows how the cycle grows from the bifurcation to large oscillations. The dashed lines are the nullclines. On the black line the voltage does not change, $du/dt = 0$, and on the green line the inductive current does not change, $di/dt = 0$. They cross at the stationary point. Close to the bifurcation the region of negative damping is narrow, and the cycle is a small ellipse around the stationary point [Fig. 10(a)]. The voltage is almost sinusoidal [Fig. 10(d)].

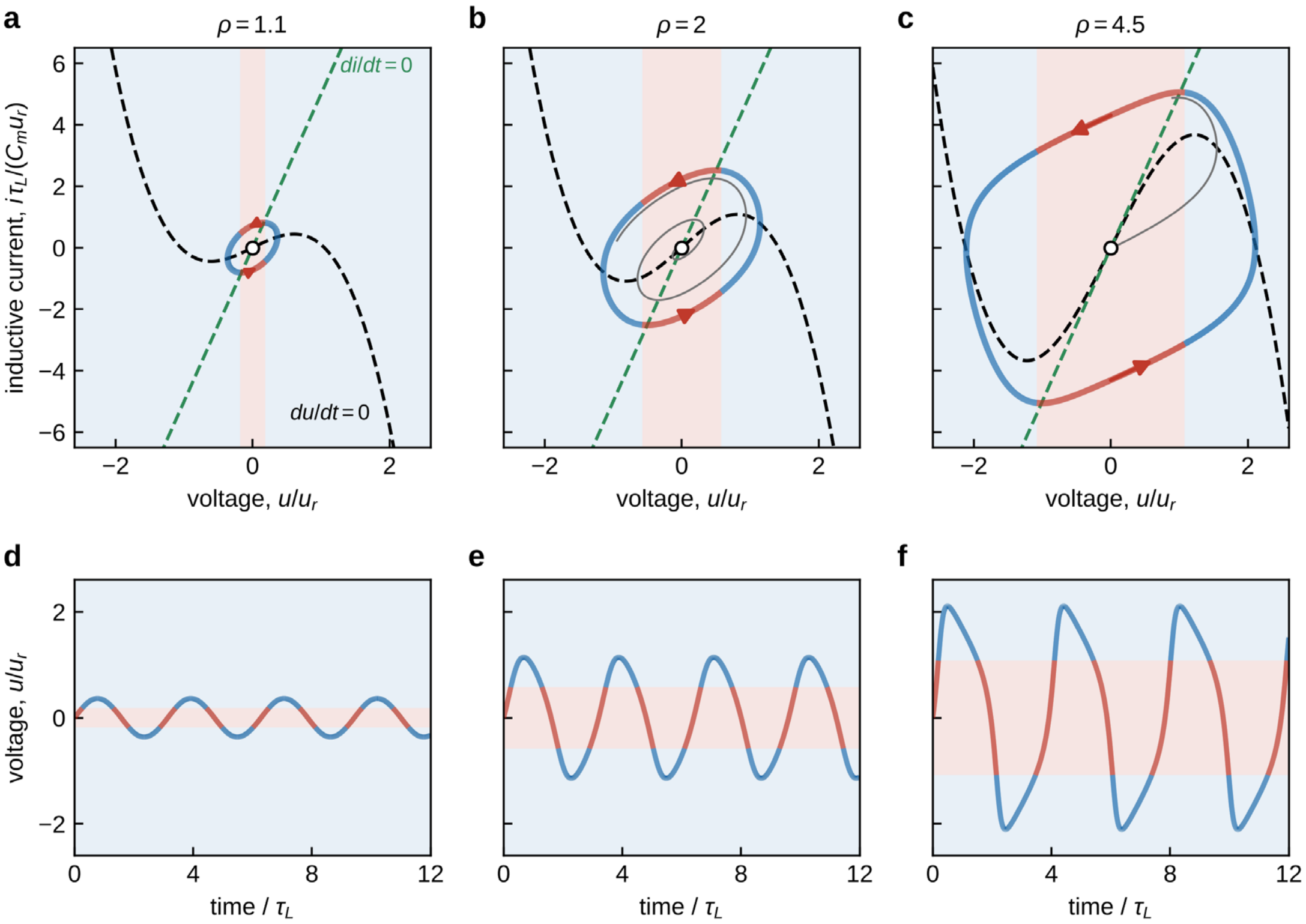

**FIG. 10.** Growth of the cycle from the bifurcation to large oscillations, for the model of Fig. 6 with $\eta = 5$. (a-c) Plane of the voltage and the inductive current, for three values of the negative conductance $\rho$. The dashed lines are the nullclines $du/dt = 0$ (black) and $di/dt = 0$ (green). The damping is negative in the central region (red) and positive in the outer regions (blue), and the cycle has the color of the region that it crosses. The open point is the stationary point. The grey lines are trajectories that start close to it. (d-f) Voltage as a function of time.

When the negative resistance increases, the region of negative damping becomes wider and the cycle grows with it [Figs. 10(b) and 10(c)]. The trajectory leaves the stationary point, crosses the red region, where it receives energy, and enters the region of positive damping, where it loses this energy. The voltage reaches its maximum when the trajectory crosses the black nullcline, and then it returns. The inductive current reaches its maximum on the green nullcline. The amplitude of the cycle is 2.00, 1.98 and 1.95 times the half width of the red region in the three cases. The factor of two is therefore maintained far from the threshold, and the voltage is in the region of positive damping during two thirds of the time. For a large negative resistance the cycle is deformed and approaches the outer parts of the black nullcline. The voltage then changes slowly in the outer regions and rapidly between them, and the oscillation is not sinusoidal [Fig. 10(f)].

We can now summarize the conditions for a stable oscillation. First, the stationary point is unstable, with $\gamma(0) < 0$. This is the local condition, which is obtained from the impedance. Second, the damping is positive at large voltage, so that the oscillation cannot grow without limit. Third, the restoring force is directed to the stationary point at any voltage, that is, $u/R_L + i_n(u)$ has the sign of $u$. This means that there is a single stationary point for the applied current. Then the system cannot remain at the point and it cannot go far away, and in the model of two variables that we consider it must arrive at a cycle [29]. In Fig. 9(b) the trajectories that start inside and outside arrive at the same cycle, and the amplitude does not depend on the initial perturbation.

The impedance thus indicates when the oscillation starts and its initial frequency, but it does not give the amplitude or the shape of the cycle, which require the complete current-voltage curve. In some systems a stable stationary point coexists with a cycle of large amplitude, and the final state depends on the initial perturbation. This is the subcritical bifurcation of Fig. 8(c).

# V. THE INDUCTOR PROVIDED BY A MATERIAL

In the previous sections the inductor is a separate branch of the circuit. In a material there is only one current, and the chemical inductor is the part of it that is delayed, as we have seen in Sec. III A. The internal variable can have a different origin in each material, but in many oscillators its effect is to change the conductance. We first obtain the inductor from the conductance, and then we consider the two main cases, in which the conductance is activated by the voltage or by the current.

## A. The inductor hidden in the conductance

Let the conduction current be the product of a conductance $g(t)$ and the total voltage $V(t)$ in the device,

$$I_c(t) = g(t)V(t) \tag{50}$$

The conductance is not a constant parameter. It is a variable of the system, which is a function of time. It can be determined by the distribution of ions, the temperature, the fraction of open channels in a membrane or the density of carriers, and it needs a time to change. It evolves toward the steady-state value $g_{eq}(V, I_c)$ with the relaxation time $\tau_g$, as

$$\tau_g \frac{dg}{dt} = g_{eq}(V, I_c) - g \tag{51}$$

This is Eq. (10), in which the slow variable is the conductance itself. The steady-state value is a function of the voltage or of the current, and this function characterizes the material. This is the structure of the memristors [13], the ionic channels of the neuron [11] and the thyristor [27]. Consider a stationary point with voltage $V_0$ and conductance $g_0$. As in Eq. (3), a small change $u$ of the voltage causes a change of the conductance $\delta g$, and the change $i_c$ of the current has two parts,

$$i_c = G_f u + i \tag{52}$$

The first part is immediate, with the fast conductance

$$G_f = g_0 \tag{53}$$

and the second part is

$$i = V_0 \delta g \tag{54}$$

This is the current that arrives late, because the conductance has to change first. Here the chemical inductor is hidden. In the equations of the material there is a conductance that relaxes and there is no inductance, but the current $i$ has the form of Eq. (6), as we show next.

## B. Conductance activated by the voltage

Consider first that the steady-state conductance is a function of the voltage, $g_{eq}(V)$, as in the conductance-activated quasi-linear memristor (CALM) [24]. From Eqs. (51) and (54) the current $i$ satisfies Eq. (6), with $\tau_L = \tau_g$ and the resistance

$$\frac{1}{R_L} = V_0 \frac{dg_{eq}}{dV} \tag{55}$$

and the inductance is $L = R_L \tau_g$, Eq. (8). The same result is obtained in the theory of memristors by the linearization of the state equation [28]. This is Eq. (11) for the conductance. If the voltage increases the conductance, $R_L$ is positive and the material provides an inductor. If the voltage decreases the conductance, $R_L$ is negative, the dynamic capacitance is positive, and the response is that of a capacitor. In this case the inductance is also negative, and the element is called a negative inductor [31]. It does not produce an instability by itself, since the time $\tau_L$ is positive.

The inductance of a coil is a constant, determined by its geometry. The inductance of a material depends on the stationary point. In this model there is no inductor at zero voltage, by Eq. (55), and the dynamic capacitance is largest in the region where the conductance changes rapidly.

Mauro et al. already observed this property in the squid axon [12]. In the membrane the voltage that drives the potassium current is measured from the equilibrium potential of this ion. At the equilibrium potential the current is zero, and the inductor disappears. On one side of this potential the slow conductance is an inductor, and on the other side it is a capacitor.

However, the fast conductance $G_f$ is positive. With $G_n = -G_f$ in Eq. (17) the damping is always positive, and the device does not oscillate with any capacitor. This memristor provides the inductor, but the negative resistance must be obtained from another element.

## C. Conductance activated by the current

Now consider that the steady-state conductance is a function of the current, $g_{eq}(I_c)$. In a Mott memristor the current heats the material and the conductance increases [17,32]. In a thyristor the current maintains its own conductive state [6]. There is a feedback, since a larger conductance gives a larger current, and this increases the conductance again. The strength of the feedback is

$$\beta = V_0 \frac{dg_{eq}}{dI_c} = \frac{d\ln g_{eq}}{d\ln I_c} \tag{56}$$

From Eqs. (51) and (54) we obtain again Eq. (6) (Sec. S3 of the supplementary material),

with the parameters

$$\tau_L = \frac{\tau_g}{1-\beta} \tag{57}$$

$$R_L = \frac{1-\beta}{\beta G_f} \tag{58}$$

$$L = \frac{\tau_g}{\beta G_f} \tag{59}$$

In this feedback $\beta$ and $G_f$ are positive. The inductance is then positive, and the feedback determines the sign of the resistance. If $\beta < 1$ the resistance is positive. If $\beta > 1$ the conductance increases more rapidly than the current, so that a larger current requires a smaller voltage, and the resistance is negative. The stationary slope is $dV/dI_c = (1-\beta)/G_f$, and the turning points of the S curve in Fig. 2(b) correspond to $\beta = 1$. Therefore a single slow variable, the conductance, provides both the inductor and the negative resistance.

The time $\tau_L$ is also negative when $\beta > 1$. This means that at constant voltage the conductance departs from the stationary value instead of relaxing to it. When the current of the device is constant the point is stable. With a capacitor only the total applied current is constant, and the point becomes unstable when the capacitance is larger than the threshold obtained from Eq. (19),

$$C_H = \frac{G_f \tau_g}{\beta-1} \tag{60}$$

The angular frequency at the threshold, from Eq. (20), is

$$\omega_H = \frac{\sqrt{\beta-1}}{\tau_g} \tag{61}$$

The frequency depends only on the relaxation time of the conductance and the strength of the feedback.

Figure 11 shows this oscillator. The stationary point is in the negative region of the S curve [Fig. 11(a)], with $\beta = 2.9$. If the capacitor is smaller than $C_H$ a perturbation decays and the device returns to the stationary point [Fig. 11(b)]. If it is larger, the oscillation grows until a steady cycle [Fig. 11(c)]. As in Sec. IV F, the instability is local, and the size of the cycle is determined by the complete S curve. The mechanism can be followed in the conductance [Fig. 11(d)]. When the conductance is low the applied current charges the capacitor and the voltage increases. The current in the device increases, and after a delay the conductance rises and the capacitor is discharged. Then the current is small, the conductance decreases, and the cycle starts again.

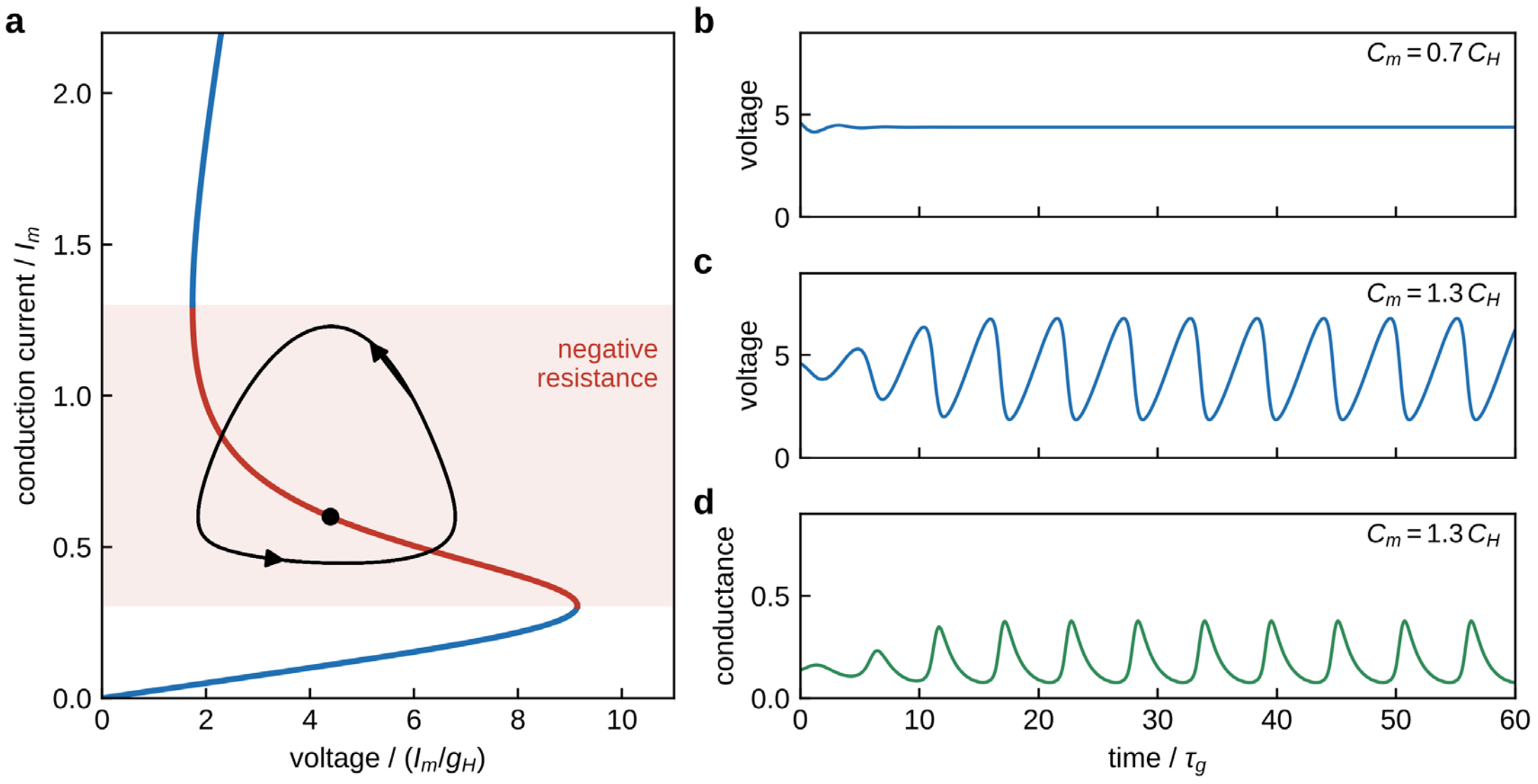

**FIG. 11.** Oscillator based on the conductance, obtained from Eqs. (50) and (51) with $C_m\, dV/dt = I_0 - gV$. The steady-state conductance is $g_{eq} = g_L + (g_H - g_L)I_c^4/(I_m^4 + I_c^4)$, where $g_L$ and $g_H$ are the low and high conductance and $I_m$ is the activation current, with $g_L = 0.025g_H$ and $I_0 = 0.6I_m$. (a) Stationary curve, with the region of negative resistance (red), the stationary point, and the cycle for $C_m = 1.3C_H$ (black). The vertical axis is the conduction current $I_c$, while the total applied current $I_0$ is constant. (b) Voltage below the threshold and (c) above the threshold, in units of $I_m/g_H$. (d) Conductance above the threshold, in units of $g_H$.

## D. The position of the negative resistance

The negative resistance can be located in the fast conduction or in the inductive branch [31]. We can now compare the two shapes of Fig. 2. In the S shape the negative resistance is contained in the inductive branch. $R_L$ and $\tau_L$ are negative, $G_f$ is positive, and the negative resistance is in series with the inductor, in agreement with the equivalent circuits of the Mott memristor [17] and the thyristor [27]. The threshold and the frequency are given by Eqs. (19)–(21), with $G_n = -G_f$ and the absolute value of $\tau_L$ in Eq. (21).

In the N shape the fast conductance is not the total conductance of Eq. (53), but the slope of the fast current when the slow variable is constant. This slope $G_f$ is negative and $R_L$ is positive. The negative resistance is in parallel with the inductor, as in Fig. 1(a), with $G_n = -G_f$. This requires two processes. In the neuron there are two conductances. The activation of the sodium conductance is much faster than the other processes and produces the negative resistance, while the slow activation of the potassium conductance is the inductor [11]. The electrochemical oscillators with a hidden negative impedance have the same structure [20,25]. The fast current decreases with the voltage, but the slow process increases it, and the stationary resistance is positive. The N shape is then hidden in the stationary curve.

The two cases are described by the same circuit, if we keep the sign of $G_f$ and we write the inductive branch with $L$ and $R_L$. The damping is

$$\gamma = \frac{G_f}{C_m} + \frac{R_L}{L} \tag{62}$$

and the determinant is

$$D_J = \frac{1+G_f R_L}{L C_m} \tag{63}$$

The stationary point is stable if both are positive. In the S shape the negative $\tau_L$ is only the ratio $L/R_L$, and not a physical relaxation time. The threshold corresponds to $\gamma = 0$, which gives the capacitance

$$C_H = -\frac{G_f L}{R_L} = -G_f \tau_L \tag{64}$$

It exists when $G_f$ and $R_L$ have opposite signs, with $1 + G_f R_L > 0$. In the S shape the last condition is always satisfied, since $1 + G_f R_L = 1/\beta$.

The two cases respond to the capacitor in opposite ways. When the negative resistance is in parallel with the inductor, the stationary point loses its stability by a Hopf bifurcation for a capacitance smaller than $C_H$. A large capacitor slows down the voltage, and the delayed current has time to compensate the negative resistance. When the negative resistance is in series with the inductor, it loses its stability for a capacitance larger than $C_H$ [26,27,33]. In this case the device alone is stable at constant current, and the capacitor allows the current of the device to change while the total current is constant. This is the reason why threshold switches and thyristors oscillate when a capacitor is added.

Table I summarizes these cases. The slow variable is the place where the inductor is hidden in each system. The three components can be distributed in different ways between the material and the external circuit, and in five of the six systems the inductor is provided by the material itself.

**TABLE I.** Components of the oscillator in different systems.

| System | Slow variable | Negative resistance | Capacitor |
| --- | --- | --- | --- |
| Coil and tunnel diode | Magnetic field | Fast current of the diode | Device and circuit |
| Nerve membrane [11,12,34] | Slow gating of the ionic channels | Fast activation of sodium | Membrane |
| Electrochemical reaction [20,25] | Coverage or concentration at the surface | Fast reaction current | Double layer |
| Memristor activated by voltage | Conductance | External element | Device or external |
| Mott memristor [17] | Temperature or metallic fraction | Self-heating, in series with the inductor in the S shape | Device or external |
| Thyristor [6,27] | Conductance | Internal feedback, in series with the inductor | External |

## E. The FitzHugh-Nagumo model

The oscillator can also be written with a current as the slow variable, instead of the conductance. This is the case of the FitzHugh-Nagumo model of the neuron [35,36], which is used in many works on oscillators and excitable systems. The equations are, for the voltage $v$ and the recovery variable $w$,

$$\frac{dv}{dt} = v - \frac{v^3}{3} - w + I_0 \tag{65}$$

$$\frac{dw}{dt} = \varepsilon(v + a - bw) \tag{66}$$

where $I_0$ is the applied current, and $\varepsilon$, $a$ and $b$ are constants. The first equation contains the capacitor, with $C_m = 1$, and a current with N shape, $v^3/3 - v$, which has a negative resistance between $v = -1$ and $v = 1$. The variable $w$ is a simplification of the slow conductance of the neuron, in which the current $i$ of Eq. (54) is used directly, and the second equation is the inductor. For the changes with respect to the stationary point the comparison with Eq. (6) gives $R_L = b$, $\tau_L = 1/(\varepsilon b)$ and $L = 1/\varepsilon$. For the usual values $b = 0.8$ and $\varepsilon = 0.08$ the inductance is 12.5, and the strength is $\eta = 20$. In fact, Nagumo et al. built the model with a tunnel diode, a capacitor and a coil [36]. In the neuron the coil does not exist, and the inductor is the slow opening of the ionic channels.

In general, when a model contains a voltage and a slow variable that increases the conduction, the inductor is the equation of the slow variable.

## F. Relation to the edge of chaos

The poles and the Nyquist plot are also the basis of the theory of local activity of Chua, which Ascoli et al. have applied to the memristors [28,33,37]. A device at a stationary point is locally active if it can supply energy to a small external signal. This is determined by the impedance. If the point is stable, a negative value of $Z'$ at some frequency is a direct signature of local activity. A device that is locally active and stable, for the given control of the current or the voltage, is at the edge of chaos. The name does not mean that the device is chaotic. It indicates that the device is prepared to produce a complex response when it is connected to other elements.

In terms of the components of the oscillator, at the edge of chaos the inductor and the negative resistance are present, but the damping is still positive. The difference with the oscillation is the value of the capacitance, and it depends on the position of the negative resistance (Sec. V D).

If the negative resistance is in parallel with the inductor, it is a fast element. It appears at high frequency, while the resistance at zero frequency and the determinant are positive. This is the case of Fig. 7(b). The device is at the edge of chaos if $C_m > C_H$, and it oscillates when the capacitance is reduced.

If the negative resistance is in series with the inductor, it is observed at low frequency. Ascoli et al. analyzed in this way a niobium oxide memristor, by a circuit that contains a resistance in parallel with an inductive branch [28]. This is the circuit of Sec. V A, and the inductance has the same expression. At constant applied current there are three situations. If $R_L$ is positive the device contains the inductor, but it is not locally active. If $R_L$ is negative and $C_m < C_H$, the device is locally active and it remains stable. This is the edge of chaos. If $C_m > C_H$ the stationary point is unstable and the device oscillates. In this case the only element that is missing at the edge of chaos is a sufficient capacitor.

In both cases the transition from the edge of chaos to the oscillation is the Hopf bifurcation [33]. Close to it the damping is small, and the device responds strongly to a perturbation at its own frequency.

# VI. EXAMPLE: THE INDUCTOR OF A THYRISTOR

We apply these ideas to the impedance of a thyristor that oscillates when it is connected to a capacitor of 4.5 nF [27]. We examine first the thyristor alone, and then the thyristor with the capacitor.

Figures 12(a) and 12(b) show the resistance and the inductance of the inductive branch of the thyristor alone, as a function of the current. The inductance is about 1 H at 10 $\mu$A. A coil of this value is a large component, while here the inductance is produced by the slow variable of a small semiconductor device. It is found at all the currents, and it decreases when the current increases, since the inductance of a material depends on the stationary point. The resistance is first positive, and it becomes negative at 11 $\mu$A, which is the first turning point of the S curve [Fig. 2(b)]. The inductor is thus present before the negative resistance appears.

The conductance explains these changes. From Eqs. (58) and (59) the feedback is $\beta = 1/(1 + R_L G_f)$, and the relaxation time of the conductance is $\tau_g = L/(R_L + 1/G_f)$, which is the intrinsic time of the thyristor [26]. With the measured parameters, listed in Table

S2 of the supplementary material, $\beta$ increases from 0.3 at 2 $\mu$A to 1.7 at 20 $\mu$A, and it crosses the value 1 at 11 $\mu$A, where the resistance changes sign. The inductance changes by a factor of 250 between 2 and 44 $\mu$A, while $\tau_g$ remains between 9 and 18 $\mu$s. A time of some microseconds is thus sufficient to produce an inductance of several henries, because the conductance is small. The variation of the inductance is mainly due to the conductance and the feedback, and not to the relaxation time.

In a recent work it was shown that the impedance measured without the external capacitor determines the region of current and capacitance in which a thyristor oscillates, and this map was confirmed by the measurement of the voltage as a function of time [26]. We use the same method here.

With the parameters of the thyristor alone we calculate the threshold capacitance, Eq. (64), which is shown in Fig. 12(c). It is the total capacitance $C_m$, and the capacitance of the thyristor itself is much smaller than 4.5 nF. Below the line the thyristor is at the edge of chaos, and above the line the stationary point is unstable. A capacitor of 4.5 nF is above the line between 11.4 and 31 $\mu$A. This agrees with the measurements, that show stable behavior at 9, 11.1 and 40 $\mu$A, and oscillations at 13, 20 and 30 $\mu$A, the last one at the limit of the range. The current of 11.1 $\mu$A belongs to the edge of chaos. The thyristor alone contains the information about the oscillator that it will form with any capacitor.

Figure 12(d) shows the capacitance measured with the external capacitor at 9 $\mu$A. At high frequency we find $C_m = 4.4$ nF, which is the external capacitor. At low frequency the capacitance is $C_{LF} = -48$ nF. The strength of the inductor is $\eta = 12$, and the time obtained from Eq. (13) is $\tau_L = 0.24$ ms. With these values Eq. (15) gives $\omega_z/2\pi = 2.2$ kHz, which is the frequency at which the measured capacitance changes sign. At this current the thyristor does not oscillate, because the resistance is positive. It contains a strong inductor without a negative resistance.

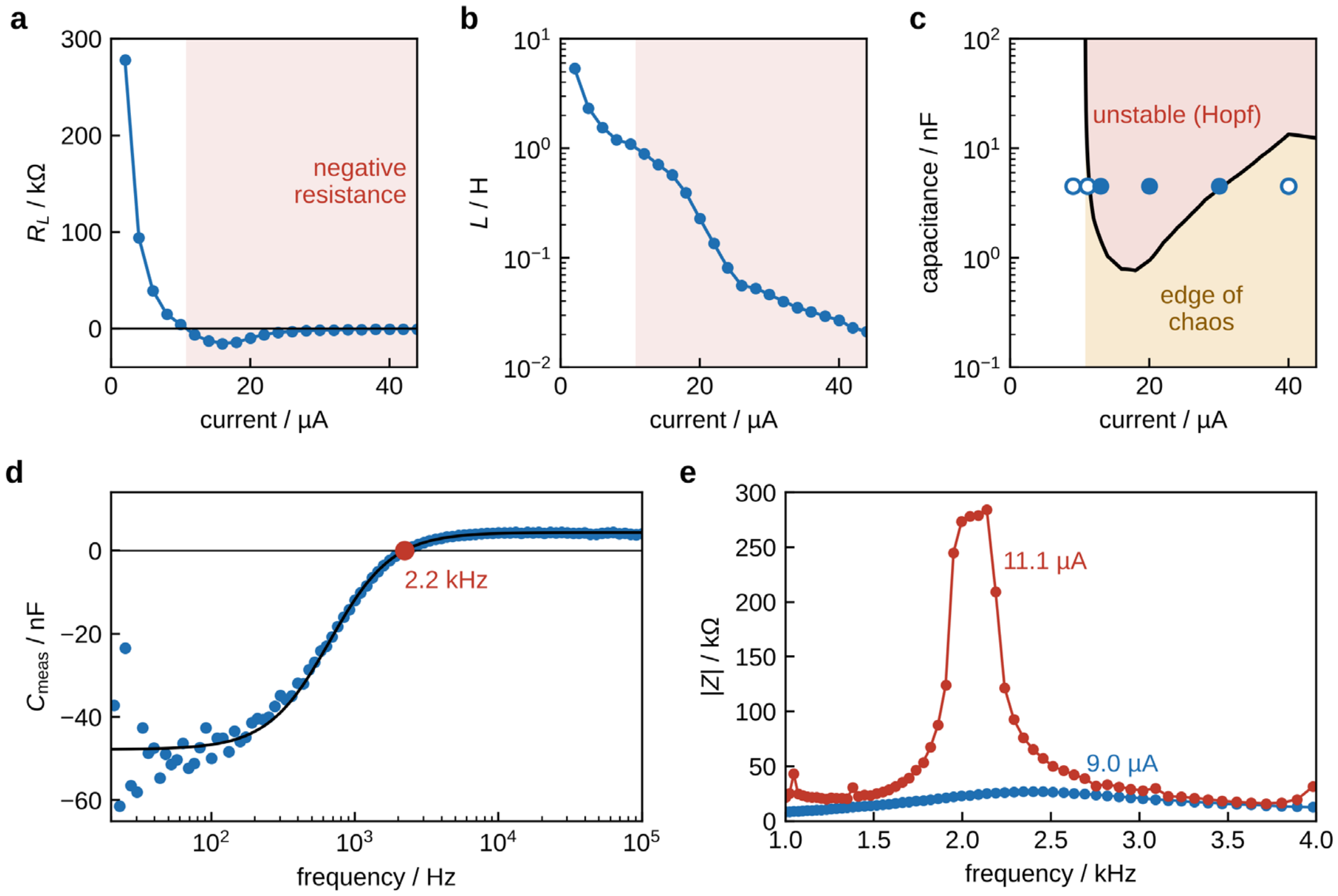

**FIG. 12.** The inductor of a thyristor. (a) Resistance and (b) inductance of the inductive branch, without external capacitor. In the shaded region the resistance is negative. (c) Threshold capacitance $C_H$ obtained from the thyristor alone, Eq. (64), with a linear interpolation of the parameters (line), and measurements with a capacitor of 4.5 nF that are stable (open points) or oscillate (filled points). (d) Capacitance measured at 9 $\mu$A with the capacitor of 4.5 nF (points), and Eq. (13) (line). The red point indicates the change of sign, at the frequency $\omega_z/2\pi$, Eq. (15). The thyristor does not oscillate at this current. (e) Modulus of the impedance $|Z|$ with the capacitor, at 9 $\mu$A and close to the oscillation, at 11.1 $\mu$A. Panels (a-c) are a new analysis of the parameters of the equivalent circuit obtained in Ref. [27] from the impedance without external capacitor. Panels (d) and (e) use the impedance data of Ref. [27] with the external capacitor. All the values are taken from the numerical data files of that work.

At 11.1 $\mu$A the resistance is negative and the system is close to the threshold. The impedance grows by a factor of ten and forms a sharp peak at 2.1 kHz [Fig. 12(e)], which is the signature of the Hopf bifurcation [27]. This frequency is close to that of the change of sign of the capacitance at 9 $\mu$A, before the negative resistance appears.

The Nyquist plot gives the distance to the oscillation. The spectrum crosses the real axis at 26 k$\Omega$ at 9 $\mu$A, and at 210 k$\Omega$ at 11.1 $\mu$A. By Eq. (42) the stability time $1/\gamma$ increases from 0.11 to 0.9 ms. The intercept is still positive at 11.1 $\mu$A, so that the stationary point is stable, in agreement with the measurement. When the current increases further the damping becomes negative and the oscillation starts.

# VII. EXAMPLES IN DIFFERENT MATERIALS

The thyristor is one case of a general situation. Many materials oscillate when they are connected to a capacitor, without any coil. We describe a few examples, in which the slow variable is a temperature, an electronic state, an ionic filament or a surface reaction. They are summarized in Table II, and a longer list is given in Table S4 of the supplementary material.

## A. Temperature: vanadium and niobium oxides

In the oxides $VO_2$, $NbO_2$ and $V_3O_5$ the conductance increases strongly with the temperature, and the current heats the material [17,38–40]. The slow variable is the temperature $T$ of the conducting channel, which is determined by the balance of the Joule heat and the heat loss,

$$C_{th} \frac{dT}{dt} = gV^2 - \kappa(T - T_0) \tag{67}$$

Here $C_{th}$ is the heat capacity, $\kappa$ is the thermal conductance and $T_0$ is the temperature of the environment. The conductance $g(T)$ follows the temperature. We consider a small change of the voltage, as in Sec. V. The behavior depends on the parameter

$$b = \frac{V_0^2}{\kappa} \frac{dg}{dT} \tag{68}$$

which compares the increase of the Joule heat with the increase of the heat loss when the temperature rises. The delayed current satisfies Eq. (6), as shown in Sec. S4 of the supplementary material, and the inductance is

$$L = \frac{C_{th}}{2g_0 \kappa b} \tag{69}$$

The heat capacity is thus the origin of the inductor. If $b > 1$ the resistance $R_L$ is negative, and the device oscillates with a capacitance larger than

$$C_H = \frac{g_0 C_{th}}{\kappa(b-1)} \tag{70}$$

This result is obtained from Eq. (64), and it is the critical capacitance that Brown et al. derived for $VO_2$ by the theory of local activity [38], when $\kappa$ is constant. They measured the temperature of the channel and the oscillation of the current. From the frequencies they obtained an effective capacitance of 8.2 nF, which is mainly due to the external circuit, and the thermal model describes the results. In $V_3O_5$ the oscillation is obtained with a capacitor of 20 nF, and the frequency is 7 kHz [40]. When the device is very small the heat is removed rapidly, and a $VO_2$ oscillator has reached 167 MHz [41].

Pickett et al. built an artificial neuron with two memristors of $NbO_2$, with capacitors between 0.5 and 5 nF, that produces trains of spikes [39]. The slow variable is the radius of the metallic channel. The previous circuits of this type used tunnel diodes, and they required a coil, as in the work of Nagumo et al. [36]. In the tunnel diode the negative resistance is fast, and the inductor must be added. In the memristor of $NbO_2$ the coil is not necessary, because the inductor is contained in the material.

## B. Electronic state: molecular crystals

In two molecular crystals of nickel the inductor has been measured directly by impedance [19,42]. It appears only when a voltage or a current is applied, as we expect from Eq. (54). The first crystal oscillates with a capacitor of 33 $\mu$F, at frequencies below 2 Hz, and the inductance is between 1 and 1.5 kH [42]. In the second crystal the inductance obtained from the impedance is 63 kH at 105 K and reaches 145 kH at 90 K. It oscillates with capacitors of 4.9 and 10 $\mu$F, and the inductance calculated from the frequency has the same order of magnitude [19]. These are enormous values for a coil, but they reflect a large resistance and a slow internal process. As we have seen in Sec. III E, the effect on the oscillation depends on the ratio of the dynamic capacitance to $C_m$, and not on the inductance alone.

## C. Ions: silver filaments

In the diffusive memristor of silver in $SiO_2$ the ions form a conducting filament that dissolves when the current is small [43]. The slow variable is the effective length of the filament. The current-voltage curve has a region of negative resistance at a current of about 100 nA. With a capacitor of 1 or 10 nF there is no regular oscillation, but the noise is strongly amplified. With 100 nF or 1 $\mu$F the device oscillates. The change of behavior is therefore between 10 and 100 nF. This experiment shows directly the transition from the edge of chaos to the oscillation when the capacitor increases, as described in Sec. V F.

## D. Ionic channels and surface reactions

The previous examples have the negative resistance in series with the inductor. In neurons and in electrochemical reactions it is in parallel. The oldest example is the squid axon. From the equations of Hodgkin and Huxley, Mauro et al. calculated the inductance of each ionic channel at the resting potential [12]. The potassium channel has $R_L = 1.2$ k$\Omega$ cm$^2$ and $L = 6.4$ H cm$^2$, and the relaxation time is $\tau_L = 5.5$ ms. The dynamic capacitance, Eq. (12), is $-4.6$ $\mu$F cm$^{-2}$, while the capacitance of the membrane is only 1 $\mu$F cm$^{-2}$. The strength of the inductor is then $\eta = 4.6$, and the capacitance changes sign at 56 Hz, Eq. (15). This is close to 61 Hz, the frequency of the complete linear equations with all the ionic channels [12]. At rest this oscillation is damped, and the comparison shows that the potassium channel is the main inductor of the axon. The calculation is described in Sec. S7 of the supplementary material.

In the oxidation of formic acid on platinum modified with bismuth, Lee et al. measured the impedance at constant potential and found a capacitive arc and an inductive loop [44]. When the potential increases, the intercept with the real axis becomes larger, it diverges, and then it is negative, as in Figs. 7(b) and 7(c). In a separate experiment at increasing current, the potential starts to oscillate in the same region of potentials, with a frequency of 4 to 6 Hz. This agrees with the condition of the Hopf bifurcation in Sec. IV E. The fast process is the blocking of the surface by adsorbed species, a slower reaction provides the delay, and the capacitor is the double layer.

An artificial neuron has been made with two organic electrochemical transistors [45]. The first one provides the fast current that corresponds to sodium. The second one corresponds to potassium. It responds with a delay, since the ions must enter the channel, and it brings the voltage back. This transistor has the function of the inductor. The neuron spikes at about 5 Hz with a capacitor of 1 $\mu$F, and up to 80 Hz with the capacitance of the transistors alone and a smaller resistance in the potassium branch.

The frequency of these oscillators goes from less than 1 Hz to more than 100 MHz. The materials and the mechanisms are very different, but the function of the slow variable is the same. In some cases the inductor has been measured by the impedance, and in others it is obtained from the model of the material, as indicated in Table II. When the oscillation consists of abrupt jumps between two states, the equivalent circuit describes the start of the oscillation, and not the complete cycle.

**TABLE II.** Examples of oscillators in which the inductor is provided by the material.

| Material | Slow variable | Capacitor | Evidence of the inductor |
| --- | --- | --- | --- |
| Thyristor [27] | Conductance | 4.5 nF | Impedance |
| $VO_2$ [38] | Temperature | 8.2 nF, effective value | Thermal model and measured temperature |
| $V_3O_5$ [40] | Temperature | 20 nF | Thermal mechanism |
| Nickel-dithiolene crystal [42] | Electronic state and temperature | 33 $\mu$F | Impedance |
| Halogen-bridged nickel crystal [19] | Electronic state | 4.9 and 10 $\mu$F | Impedance |
| Silver in $SiO_2$ [43] | Effective length of the filament | 100 nF and 1 $\mu$F | Effect of the capacitor and model |
| Squid axon [11,12] | Potassium conductance | Membrane, 1 $\mu$F $cm^{-2}$ | Impedance and model. Damped oscillation at rest |
| Formic acid on Pt-Bi [44] | Coverage of the surface | Double layer | Impedance |
| Organic transistors [45] | Ions in the channel | 1 $\mu$F, or the transistors | Inferred from the delayed current |

## VIII. HOW TO FIND THE COMPONENTS IN A DEVICE

The previous results provide a practical method to analyze a device that is a candidate for an oscillator. It follows the recipe based on impedance spectroscopy that was proposed for the spiking neurons [22]. The questions and the measurements are listed in Table III. The answers refer to the vicinity of a stationary point, and to a device with one dominant slow variable.

**TABLE III.** Identification of the components of the oscillator in a device.

| Question | Measurement | Answer |
| --- | --- | --- |
| Which is the capacitor? | Capacitance at high frequency | $C_m$ |
| Is there an inductor? | Capacitance at low frequency, $C_{LF}$ | Yes, if it is smaller than $C_m$. The strength is $\eta = 1 - C_{LF}/C_m$ |
| Is there a negative resistance in series with the inductor? | Slope of the stationary current-voltage curve | Yes, if the slope is negative. A contact resistance can hide it, and then the sign of $R_L$ must be obtained from the impedance [26] |
| Is there a negative resistance in parallel with the inductor? | Real part of the admittance above the frequency $1/\tau_L$ | Yes, if it is negative while the stationary slope is positive |
| Which component must be added? | Comparison of $C_m$ with $C_H$, Eq. (64) | A capacitor, or a negative resistance if the device does not contain it |
| How far is the oscillation? | Intercept of the Nyquist plot with the real axis | $1/(\gamma C_m)$, Eq. (42). It is positive if the point is stable, and infinite at the threshold |
| Which is the frequency? | Frequency $\omega_z$ at which the capacitance changes sign, if $C_{LF} < 0$ | It is equal to $\omega_H$ at the threshold |

When there are several slow processes, one of them can produce a positive capacitance that hides the inductor at low frequency. The inductor is then found in the intermediate frequencies, and it is necessary to examine the complete spectrum of the capacitance. This is the case of materials in which the ions store charge and also control the conduction [24].

## IX. CONCLUSIONS

The basic oscillator with a negative resistance needs a capacitor and an inductor, and in many materials the inductor is hidden. The capacitor and the negative resistance produce an instability, and the inductor provides the restoring force that brings the voltage back, so that the system moves around the stationary point. This function does not require a coil. In a material it is performed by the chemical inductor, that is, a conduction current that is delayed with respect to the voltage, and it is obtained when the conductance increases slowly after a change of the voltage or the current. In the examples that we have described the slow variable is a temperature, an electronic state, the length of a filament or the coverage of a surface, and its function is the same.

The delay produces a negative dynamic capacitance, which reveals the presence of the inductor in the impedance. The strength of the inductor is not given by the value of the inductance, but by the ratio of the dynamic capacitance to the capacitance of the circuit, which determines the frequency at which the measured capacitance is zero. At the threshold this is the frequency of the oscillation. When the negative resistance is in parallel with the inductor, the oscillation starts when the inductor responds later than the time in which the voltage leaves the stationary point. The poles of the impedance, which are the eigenvalues of the Jacobian matrix, determine the stability, and the intercept of the Nyquist plot with the real axis indicates the distance to the oscillation. The amplitude is a property of the complete current-voltage curve, and it is reached when the average damping along the cycle is zero.

The capacitor, the negative resistance and the inductor are three separate functions that can be provided by the material or by the external circuit. A memristor in which the voltage increases the conductance provides the inductor only. In a Mott memristor or a thyristor the conductance is activated by the current, and it provides the inductor and the negative resistance, and it oscillates when a sufficient capacitor is added. With a smaller capacitor the device is stable but locally active, at the edge of chaos. These ideas allow us to recognize the components that a device already contains, and those that must be added to obtain an oscillator.

## SUPPLEMENTARY MATERIAL

The supplementary material contains the derivation of the equations, the thermal model, the parameters of the simulations and of the thyristor, the inductors of the squid axon, and a catalogue of material oscillators.

## AI USE STATEMENT

ChatGPT (GPT-6.2 Sol with high reasoning, OpenAI) and Claude (Opus 5.6, Anthropic) were used as assistance tools in the preparation of this work, including the analysis, simulations, figures and writing. The author directed the work, checked the results and takes full responsibility for the content.

# Supplementary material: How material oscillators work: A tutorial on the hidden inductor

**Juan Bisquert**

Instituto de Tecnología Química (ITQ), Consejo Superior de Investigaciones Científicas-Universitat Politècnica de València, 46022, Valencia, Spain.

Email: jbisquer@itq.upv.es

## S1. EQUATION OF THE OSCILLATOR

We derive the equation of the damped oscillation, Eq. (16) of the main text. The two equations for the changes of the voltage $u$ and the inductive current $i$, with the linear form of the negative resistance, are

$$C_m \frac{du}{dt} = G_n u - i \tag{S1}$$

$$\tau_L \frac{di}{dt} = \frac{u}{R_L} - i \tag{S2}$$

We calculate the derivative of Eq. (S1) and we substitute $di/dt$ from Eq. (S2). The current $i$ is then eliminated with Eq. (S1), and we obtain

$$\frac{d^2u}{dt^2} + \left(\frac{1}{\tau_L} - \frac{G_n}{C_m}\right)\frac{du}{dt} + \frac{1}{\tau_L C_m}\left(\frac{1}{R_L} - G_n\right)u = 0 \tag{S3}$$

The coefficient of the first derivative is the damping $\gamma$, Eq. (17). Since $L = R_L\tau_L$, the last coefficient is $\omega_0^2$, Eq. (18). The solutions have the form $\exp(\lambda t)$, where $\lambda$ is the pole of the impedance, Eq. (29),

$$\lambda = -\frac{\gamma}{2} \pm \sqrt{\frac{\gamma^2}{4} - \omega_0^2} \tag{S4}$$

If $\omega_0^2 > \gamma^2/4$ the voltage oscillates, and the amplitude decays or grows as $\exp(-\gamma t/2)$. At the threshold $\gamma = 0$ and $\lambda = \pm j\omega_0$. With $G_n = C_m/\tau_L$ the frequency is

$$\omega_H^2 = \frac{1}{\tau_L C_m}\left(\frac{1}{R_L} - \frac{C_m}{\tau_L}\right) = \frac{1}{\tau_L^2}\left(\frac{\tau_L}{R_L C_m} - 1\right) \tag{S5}$$

The quantity $\tau_L/(R_L C_m)$ is the strength $\eta$, and $\tau_L/(R_L C_m) - 1 = -C_{LF}/C_m$. This gives Eqs. (21) and (23) of the main text.

The condition $\omega_0^2 > 0$ requires $1/R_L > G_n$. The slope of the total stationary current is $1/R_L - G_n$, so that it is positive. In this case there is a single stationary point for each applied current, as in Fig. 3 of the main text.

When the voltage change is not small, the term $G_n u$ is replaced by $-i_n(u)$, and the same procedure gives Eq. (47). For the cubic curve of Fig. 6, with $\rho = G_n\tau_L/C_m$, the damping is $\gamma(u) = (1 - \rho + 3u^2/u_r^2)/\tau_L$, which changes sign at $u_d = u_r\sqrt{(\rho - 1)/3}$. Close to the threshold the oscillation is $u = A\cos\theta$, and the average of $u^2(du/dt)^2$ is $A^2/4$ times the average of $(du/dt)^2$. Equation (49) then gives $1 - \rho + 3A^2/(4u_r^2) = 0$, that is, $A = 2u_d$. In the simulation the average of $\gamma$ with the weight $(du/dt)^2$ is zero with a precision better than $10^{-4}/\tau_L$ for $\rho$ between 1.05 and 3.

## S2. ADMITTANCE AND MEASURED CAPACITANCE

For a small signal of angular frequency $\omega$ the time derivative is replaced by $j\omega$, where $j$ is the imaginary unit. The circumflex denotes a small amplitude, as in the main text. From Eq. (S2) the admittance of the inductive branch is $\hat{\imath}/\hat{u} = 1/[R_L(1 + j\omega\tau_L)]$. The admittance of the complete circuit, Eq. (27) with $s = j\omega$, is

$$Y(\omega) = j\omega C_m - G_n + \frac{1}{R_L(1+j\omega\tau_L)} \tag{S6}$$

The capacitance is the imaginary part divided by the frequency,

$$C_{meas}(\omega) = \frac{\operatorname{Im} Y}{\omega} = C_m - \frac{\tau_L/R_L}{1+\omega^2\tau_L^2} \tag{S7}$$

which is Eq. (13). The capacitance is zero at the frequency

$$\omega_z^2 = \frac{1}{\tau_L^2}\left(\frac{\tau_L}{R_L C_m} - 1\right) \tag{S8}$$

This is Eq. (15). It is equal to the Hopf frequency of Eq. (S5) at the threshold. At $\omega_z$ the last term of Eq. (S6) has the real part $C_m/\tau_L$, and the admittance is $Y = C_m/\tau_L - G_n = \gamma C_m$. This is the inverse of the intercept with the real axis, Eq. (42). At the threshold it is zero, and the impedance becomes infinite.

## S3. INDUCTOR OBTAINED FROM THE CONDUCTANCE

The current is $I_c(t) = g(t)V(t)$, and the conductance relaxes to $g_{eq}$ with the time $\tau_g$. For the small changes $u$ and $\delta g$ we have $i_c = G_f u + i$, with $G_f = g_0$ and $i = V_0 \delta g$.

### A. Conductance activated by the voltage

If $g_{eq}$ depends on the voltage, the change of the conductance satisfies

$$\tau_g \frac{d\delta g}{dt} = \frac{dg_{eq}}{dV} u - \delta g \tag{S9}$$

We multiply by $V_0$ and we obtain the equation of the inductive branch, with $\tau_L = \tau_g$ and $1/R_L = V_0 \, dg_{eq}/dV$.

### B. Conductance activated by the current

If $g_{eq}$ depends on the current, we have instead

$$\tau_g \frac{d\delta g}{dt} = \frac{dg_{eq}}{dI_c}\left(G_f u + V_0 \delta g\right) - \delta g \tag{S10}$$

We multiply by $V_0$ and we use the feedback $\beta = V_0 \, dg_{eq}/dI_c$,

$$\tau_g \frac{di}{dt} = \beta G_f u - (1 - \beta) i \tag{S11}$$

Dividing by $1 - \beta$ this equation takes the form of Eq. (S2), with the values of $\tau_L$ and $R_L$ in Eqs. (57) and (58), and the product $R_L \tau_L$ is the inductance $L = \tau_g/(\beta G_f)$. The stationary slope is obtained from the sum of the two branches,

$$\frac{dI_c}{dV} = G_f + \frac{1}{R_L} = \frac{G_f}{1-\beta} \tag{S12}$$

For the threshold we use $G_n = -G_f$ in $G_n = C_m/\tau_L$. This gives $C_H = -G_f\tau_L = G_f\tau_g/(\beta - 1)$, Eq. (60). Introducing this value in Eq. (S5) we obtain $\omega_H^2 = (\beta - 1)/\tau_g^2$, Eq. (61).

## S4. THE THERMAL MODEL

In the oxides the conductance $g(T)$ depends on the temperature, which satisfies the heat balance, Eq. (67). At the stationary point $g_0V_0^2 = \kappa(T_s - T_0)$, where $T_s$ is the stationary temperature. The derivatives are calculated at $T_s$. A small change $\delta T$ satisfies

$$C_{th}\frac{d\delta T}{dt} = 2g_0V_0u + \left(V_0^2\frac{dg}{dT} - \kappa\right)\delta T \tag{S13}$$

The delayed current is $i = V_0(dg/dT)\delta T$. With the parameter $b = (V_0^2/\kappa)dg/dT$ we find

$$C_{th}\frac{di}{dt} = 2g_0\kappa bu - \kappa(1 - b)i \tag{S14}$$

which is the equation of the inductive branch with

$$\tau_L = \frac{C_{th}}{\kappa(1-b)} \tag{S15}$$

$$R_L = \frac{1-b}{2g_0b} \tag{S16}$$

The product is the inductance, Eq. (69), and $C_H = -g_0\tau_L$ gives Eq. (70). For small changes this model is equivalent to the conductance activated by the current. Comparing Eqs. (S14) and (S11) we obtain

$$\beta = \frac{2b}{1+b} \tag{S17}$$

$$\tau_g = \frac{C_{th}}{\kappa(1+b)} \tag{S18}$$

The turning point of the S curve is at $b = 1$, which corresponds to $\beta = 1$.

If the thermal conductance depends on the temperature, $\kappa(T)$, the heat loss contains the additional term $(d\kappa/dT)(T_s - T_0)\delta T$. We define

$$\Gamma = \left(\frac{1}{g}\frac{dg}{dT} - \frac{1}{\kappa}\frac{d\kappa}{dT}\right)(T_s - T_0) - 1 \tag{S19}$$

and the threshold is

$$C_H = \frac{g_0C_{th}}{\kappa\Gamma} \tag{S20}$$

which exists if $\Gamma > 0$. This is the critical capacitance of Brown et al. [1]. When $\kappa$ is constant, $\Gamma = b - 1$ and we recover Eq. (70).

## S5. SIMULATIONS

The equations were solved numerically with a Runge-Kutta method of orders 4 and 5 with adaptive step, in Python (function solve_ivp of SciPy). The relative tolerance is $10^{-10}$, $10^{-8}$ in Fig. 8 and $10^{-9}$ in Figs. 10 and 11, and the absolute tolerance is smaller by a factor of 100 or more. The amplitudes are measured after the initial transient. We describe here the equations and the parameters of each figure of the main text. In Figs. 6 to 10 we use $\rho = G_n\tau_L/C_m$, which is the negative conductance relative to the threshold.

Figure 3. The N curve is $I_n = 1.6V^3 - 3.75V^2 + 2.55V$ in arbitrary units. The stationary point is at the center of the negative region, $V_0 = 0.78$, where the slope is $-G_n = -0.38$. The inductive branch has $1/R_L = 5G_n$ and $I_{L0} = V_0/R_L$. The initial displacement of the voltage is 0.2 in Fig. 3(a) and 0.01 in Fig. 3(b), and the initial inductive current is $I_{L0}$.

Figure 4. The N curve is that of Fig. 3, and the circuit does not contain the inductor, $C_m\, dV/dt = I_0 - I_n(V)$, with $I_0 = I_n(V_0)$. The time is in units of $C_m/G_n$. The initial displacements of the voltage are $\pm 0.02$ and $\pm 0.72$. The two stable points are at $V = 0.29$ and $V = 1.27$. The straight line in Fig. 4(a) has the slope 0.45.

Figure 6. With the voltage in units of $u_r$, $x = u/u_r$, the time in units of $\tau_L$, $\xi = t/\tau_L$, and the current in units of $C_m u_r/\tau_L$, $y = i\tau_L/(C_m u_r)$, the equations are

$$\frac{dx}{d\xi} = \rho x - x^3 - y \tag{S21}$$

$$\frac{dy}{d\xi} = \eta x - y \tag{S22}$$

with $\eta = 5$. The amplitude of the steady oscillation close to the threshold is calculated as follows. For $x = A\cos\theta$, where $\theta$ is the phase, the average energy supplied by the negative resistance must compensate the loss. The component of $x^3$ at the frequency of the oscillation is $(3/4)A^3\cos\theta$, and the condition $\rho - (3/4)A^2 = 1$ gives

$$A = \sqrt{\frac{4(\rho-1)}{3}} \tag{S23}$$

This is the line in Fig. 6(d). The simulation agrees with this approximation within 0.3% in the interval of the figure. The initial values of $x$ are 0.3, 0.01 and 0.03 in Figs. 6(a) to 6(c), with $y = 0$. In Fig. 6(d) the initial value is 0.2, and the amplitude is the maximum between the times 600 and 700.

Figure 7. The spectra are obtained from Eq. (28), which in units of $\tau_L/C_m$ is $ZC_m/\tau_L = (x + 1)/[x^2 + (1 - \rho)x + \eta - \rho]$, with $x = s\tau_L$. The intercept with the real axis is $1/(1 - \rho)$, at $\omega\tau_L = 2$.

Figure 8. In (a) the trace and the determinant are $T_J\tau_L = \rho - 1$ and $D_J\tau_L^2 = \eta - \rho$, and the dotted line is $D_J = T_J^2/4$. In (b) the equations are Eqs. (S21) and (S22) with $\eta = 5$. In (c) the right side of Eq. (S21) is replaced by $\rho x + x^3 - x^5 - y$. These are the equations of a single oscillator of Ref. [30] of the main text, with $m = \rho - 1$, the frequency $\omega = 2$ at the Hopf bifurcation, and $b = -1$, $c = 0$ in (b) and $b = c = 1$ in (c). The method that gives Eq. (S23) provides the line in (c), which is Eq. (40) of the main text, $\rho = 1 - (3/4)A^2 + (5/8)A^4$. In this approximation the stable and the unstable cycles meet at $\rho = 0.775$, with $A = 0.77$. The initial values of $x$ are 0.3 in (b) and 1.3 in (c), with $y = 0$, and the amplitude is measured at the time 400. The unstable cycle is calculated with the time

reversed, from $x = 0.05$ and up to the time 600. The simulation agrees with the lines within 0.6%.

In Fig. 8(d) a change of the applied current is added to Eq. (S21), with $\rho = 1.4$ and $\eta = 0.4$. The stationary points satisfy $x^3 - (\rho - \eta)x = I$, where $I$ is this change in units of $C_m u_r/\tau_L$. The turning points are at $x = \pm 0.58$ and $I = \mp 0.38$. At these points the local value of $\rho$, which is $1.4 - 3x^2$, is equal to $\eta$, so that $D_J = 0$ and $T_J\tau_L = -0.6$, as in Fig. 8(a).

Figure 9. The equations are Eqs. (S21) and (S22) with $\rho = 1.3$. The initial values of $x$ are 0.03 and 1, with $y = 0$. The amplitude of the cycle is 0.63, and $2u_d/u_r = 0.63$.

Figure 10. The equations are Eqs. (S21) and (S22) with $\eta = 5$. The nullclines are $y = \rho x - x^3$ and $y = \eta x$, and the damping changes sign at $x = \pm\sqrt{(\rho - 1)/3}$. The initial values are $x = 0.03$ and $y = 0$, and the cycles are obtained after the time 180. The amplitudes of the cycles are 0.37, 1.14 and 2.11, and the periods are 3.14, 3.20 and 3.92, in units of $\tau_L$.

Figure 11. The voltage is in units of $I_m/g_H$, the capacitance in units of $g_H\tau_g$ and the time in units of $\tau_g$. With $I_0 = 0.6I_m$ the stationary voltage is 4.38, the feedback is $\beta = 2.89$, the threshold is $C_H = 0.072$ and $\omega_H = 1.38/\tau_g$. The initial voltage is 1.05 times the stationary value, with the stationary conductance. Table S1 shows the result of the simulation for several values of the capacitance, between the times 1500 and 1600. The oscillation appears between $0.98C_H$ and $1.01C_H$, and close to the threshold the frequency agrees with $\omega_H$. The frequency decreases when the cycle becomes larger.

**TABLE S1.** Oscillation based on the conductance, simulation for different capacitances. The amplitude is half of the difference between the maximum and the minimum of the voltage, in units of $I_m/g_H$.

| $C_m/C_H$ | Amplitude | Frequency, $\omega\tau_g$ |
| --- | --- | --- |
| 0.98 | 0 | No oscillation |
| 1.01 | 0.51 | 1.37 |
| 1.05 | 1.12 | 1.32 |
| 1.30 | 2.47 | 1.12 |

## S6. PARAMETERS OF THE THYRISTOR

Table S2 contains the parameters of the thyristor without external capacitor, obtained from the impedance data of Ref. [2]. The values of $G_f$, $R_L$ and $L$ are the parameters of the equivalent circuit. The feedback $\beta = 1/(1 + R_L G_f)$, the relaxation time of the conductance $\tau_g = L/(R_L + 1/G_f)$ and the threshold $C_H = -G_f L/R_L$ are calculated from them. For the line of Fig. 12(c) we interpolate linearly $R_L$, $L$ and $1/G_f$ between the measured currents, and then we calculate $C_H$.

**TABLE S2.** Parameters of the thyristor as a function of the current. The threshold capacitance exists only when $R_L$ is negative.

| $I_0$ ($\mu$A) | $1/G_f$ (k$\Omega$) | $R_L$ (k$\Omega$) | $L$ (H) | $\beta$ | $\tau_g$ ($\mu$s) | $C_H$ (nF) |
|---|---|---|---|---|---|---|
| 2 | 112 | 278 | 5.33 | 0.29 | 13.7 | – |
| 4 | 81.1 | 94.0 | 2.32 | 0.46 | 13.3 | – |
| 6 | 70.6 | 39.3 | 1.55 | 0.64 | 14.1 | – |
| 8 | 66.8 | 14.8 | 1.20 | 0.82 | 14.7 | – |
| 10 | 67.5 | 4.13 | 1.09 | 0.94 | 15.2 | – |
| 12 | 60.5 | −6.54 | 0.892 | 1.12 | 16.5 | 2.25 |
| 14 | 53.7 | −12.8 | 0.709 | 1.31 | 17.3 | 1.03 |
| 16 | 46.5 | −15.5 | 0.568 | 1.50 | 18.3 | 0.787 |
| 18 | 35.7 | −14.4 | 0.391 | 1.67 | 18.3 | 0.762 |
| 20 | 24.1 | −10.0 | 0.227 | 1.71 | 16.1 | 0.939 |
| 22 | 15.7 | −6.31 | 0.135 | 1.68 | 14.5 | 1.37 |
| 24 | 10.2 | −4.24 | 0.0811 | 1.71 | 13.5 | 1.87 |
| 26 | 7.34 | −3.05 | 0.0557 | 1.71 | 13.0 | 2.49 |
| 28 | 6.86 | −2.28 | 0.0526 | 1.50 | 11.5 | 3.36 |
| 30 | 6.06 | −1.79 | 0.0460 | 1.42 | 10.8 | 4.25 |
| 32 | 5.36 | −1.42 | 0.0399 | 1.36 | 10.1 | 5.25 |
| 34 | 4.64 | −1.16 | 0.0351 | 1.33 | 10.1 | 6.51 |
| 36 | 4.11 | −0.939 | 0.0321 | 1.30 | 10.1 | 8.31 |
| 38 | 3.62 | −0.774 | 0.0292 | 1.27 | 10.3 | 10.4 |
| 40 | 3.15 | −0.637 | 0.0268 | 1.25 | 10.7 | 13.4 |
| 42 | 2.90 | −0.610 | 0.0228 | 1.27 | 10.0 | 12.9 |
| 44 | 2.88 | −0.592 | 0.0211 | 1.26 | 9.2 | 12.4 |

## S7. INDUCTORS OF THE SQUID AXON

We obtain the inductors of the squid axon from the equations of Hodgkin and Huxley [3], following the calculation of Mauro et al. [4]. The potassium current is $I_K = g_K n^4 (V - E_K)$, where $g_K$ is the maximum conductance, $n$ is the activation variable and $E_K$ is the equilibrium potential. The variable $n$ relaxes to the value $n_\infty(V)$ with the time $\tau_n$. This is a conductance activated by the voltage, as in Sec. S3 A, and the resistance of the inductive branch is

$$\frac{1}{R_L} = 4 g_K n_\infty^3 \frac{dn_\infty}{dV} (V - E_K) \tag{S24}$$

The inductance is $L = R_L \tau_n$. At $V = E_K$ we have $1/R_L = 0$ and the inductor disappears. The sodium current is $I_{Na} = g_{Na} m^3 h (V - E_{Na})$, and the same calculation is applied to the activation $m$ and the inactivation $h$.

Table S3 shows the values at the resting potential, at 6.3 °C. The potassium activation and the sodium inactivation are inductors. The sodium activation has a negative $R_L$, and it produces the negative resistance. The dynamic capacitance of potassium is the largest one, so that this channel is the main inductor of the axon. The sum of the three values and the capacitance of the membrane, 1 $\mu$F cm$^{-2}$, is $C_{LF} = -4.1\ \mu$F cm$^{-2}$.

With the potassium inductor alone, $\eta = 4.6$ and $\omega_z = \sqrt{\eta - 1}/\tau_n$ gives a frequency of 56 Hz. The linear equations with the four variables, the voltage and the three gating variables, give 61.0 Hz, which is the value of Mauro et al. [4]. At the resting potential the oscillation is damped, and there is no Hopf bifurcation.

**TABLE S3.** Ionic channels of the squid axon at the resting potential, calculated from the equations of Hodgkin and Huxley at 6.3 °C.

| Variable | $R_L$ (k$\Omega$ cm$^2$) | $\tau_L$ (ms) | $L$ (H cm$^2$) | $C_{dyn}$ ($\mu$F cm$^{-2}$) |
|---|---|---|---|---|
| Potassium activation, $n$ | 1.18 | 5.46 | 6.43 | −4.6 |
| Sodium inactivation, $h$ | 14.0 | 8.52 | 119 | −0.6 |
| Sodium activation, $m$ | −2.32 | 0.24 | −0.55 | 0.1 |

## S8. CATALOGUE OF MATERIAL OSCILLATORS

Table S4 presents a list of materials in which an oscillation has been observed without a coil. It extends Table II of the main text. The slow variable is the place of the inductor. The last column indicates how the inductor is known. In some systems an inductive response has been measured by impedance. In others the oscillation has been measured and the slow variable is obtained from a physical model.

**TABLE S4.** Oscillators in which the inductor is provided by the material.

| Material | Slow variable | Capacitor | Observation |
|---|---|---|---|
| Thyristor [2] | Conductance | 4.5 nF | Inductor measured by impedance. Oscillation between 13 and 30 $\mu$A |
| Nickel-dithiolene crystal [5] | Electronic state and temperature | 33 $\mu$F | Inductor measured by impedance, 1 to 1.5 kH. Below 2 Hz |
| Halogen-bridged nickel crystal [6] | Electronic state | 4.9 and 10 $\mu$F | Inductor measured by impedance, up to 145 kH |
| $VO_2$, lateral device [1] | Temperature of the channel | 8.2 nF, effective value, mainly external | Temperature measured. Thermal model |
| $VO_2$, thin film [7] | Fraction of metallic phase | About 100 pF, of the device | About 0.5 MHz, in series with a resistor |

| Material | Slow variable | Capacitor | Observation |
| --- | --- | --- | --- |
| $VO_2$, percolation [8] | Fraction of metallic phase | Device and cables | Avalanches triggered by the voltage |
| $VO_2$, coupled oscillators [9] | Metallic phase | Device and external | Synchronization of two oscillators |
| $VO_2$ neurons [10] | Metallic phase | External | Neuronal spikes |
| $VO_2$, nanoscale gap [11] | Metallic phase | Stray capacitance | 167 MHz |
| $NbO_2$ neuristor [12] | Radius of the metallic channel | 0.5 to 5.1 nF | Two coupled devices, neuronal spikes |
| $NbO_x$ film [13] | Temperature of the filament | Circuit | Thermal model of the filament |
| $V_3O_5$ [14] | Temperature | 20 nF | 7 kHz |
| $TaO_x$ [15] | Temperature | External | Electrothermal model |
| $NdNiO_3$ [16] | Temperature | About 0.5 nF | MHz range. Thermal model |
| $SmNiO_3$ [17] | Temperature | Up to 4 $\mu$F | 1 to 8 kHz. The oscillation is damped if the capacitor is small |
| Silver in $SiO_2$ [18] | Effective length of the filament | 100 nF and 1 $\mu$F | No regular oscillation with 1 and 10 nF |
| Squid axon [3,4] | Potassium conductance | Membrane | Inductor measured by impedance and calculated from the model. Damped oscillation at rest, 61 Hz |
| Formic acid on Pt-Bi [19] | Coverage of the surface | Double layer | Inductive loop in the impedance at constant potential. Oscillation of the potential in a current scan, 4 to 6 Hz |
| Hydrogen on Pt [20] | Coverage of the surface | Double layer | Hidden negative impedance |
| Copper deposition [21] | Effective area of the electrode | Double layer | Hidden negative resistance |
| Organic transistors [22] | Ions in the channel | 1 $\mu$F, or the transistors | Two transistors. Inductor inferred from the delayed current. 5 Hz, and up to 80 Hz |

The oxides show that the same element can have different descriptions. In $VO_2$ the oscillation has been explained by the heating of a channel [1] and by the electrical triggering of the phase transition [8]. In $NbO_2$ the negative resistance appears at about 400 K, well below the temperature of the Mott transition, which is about 1000 K [23]. The microscopic origin is different, but in all these cases the conductance needs a time to follow the electrical excitation.

Two materials show directly the effect of the capacitor. In silver filaments the oscillation appears between 10 and 100 nF [18]. In $SmNiO_3$ the oscillation is damped when the capacitor is smaller than about 0.5 $\mu$F, and it is stable for larger values [17]. This agrees qualitatively with the behavior that we expect when the negative resistance is in series with the inductor. In $SmNiO_3$ a voltage is applied through a resistance, which also determines the threshold.

In many of these oscillators the voltage jumps between two states, and the cycle is far from a sinusoidal oscillation. The period is then given by the charge and discharge of the capacitor between the two thresholds. The inductor describes the stability of the stationary point and the start of the oscillation.